\documentclass[journal]{IEEEtran}
\usepackage{amsmath,amsfonts,amssymb}
\usepackage{bm}
\usepackage{mathtools}
\usepackage{amsthm}
\usepackage{array,booktabs}
\usepackage{graphicx}
\usepackage[nocompress]{cite}
\usepackage{url}

\newtheorem{proposition}{Proposition}
\newtheorem{theorem}{Theorem}
\newtheorem{remark}{Remark}
\newcommand{\blkdiag}{\operatorname{blkdiag}}
\begin{document}

\title{Sensing Privacy in ISAC: A General Design Framework Based on Misspecified CRB}

\author{Borui~Du,~\IEEEmembership{Graduate Student Member,~IEEE,}
        Kaitao~Meng,~\IEEEmembership{Senior Member,~IEEE,}
        Kawon~Han,~\IEEEmembership{Member,~IEEE,}
        and~Christos~Masouros,~\IEEEmembership{Fellow,~IEEE}%
\thanks{Borui Du and Christos Masouros are with the Department of Electronic and Electrical Engineering, University College London, London WC1E 6BT, U.K. (e-mail: borui.du.24@ucl.ac.uk, c.masouros@ucl.ac.uk).}%
\thanks{Kaitao Meng is with the Department of Electrical and Electronic Engineering, University of Manchester, Manchester, U.K. (e-mail: kaitao.meng@manchester.ac.uk).}%
\thanks{Kawon Han is with the Department of Electrical Engineering, Ulsan National Institute of Science and Technology (UNIST), Ulsan 44919, South Korea (e-mail: kawon.han@unist.ac.kr).}}

\maketitle

\begin{abstract}
\space Integrated sensing and communication (ISAC) introduces unprecedented privacy vulnerabilities, as it allows a passive sensing eavesdropper (Eve) to estimate target parameters from intercepted echoes.
Existing sensing privacy designs mainly suppress or distort Eve's received signals.
Less attention has been paid to how Eve's estimation accuracy is affected by the model misspecification arising from the lack
of an explicit reference-channel model at Eve.
In this paper, we derive the base station (BS) Cram\'er--Rao bound (CRB) and Eve's misspecified CRB (mCRB) of multi-target delay--Doppler
(DD) estimation for multiple waveforms, incorporating the misspecification of Eve's channel model.
We analytically characterize Eve's and the BS's physical sensing regions of interest (ROIs) and define a protected sector for
sensing privacy within their overlap. Using these bounds, we optimize data-domain power allocation to maximize the worst-case
ratio of Eve's mCRB to the BS's CRB in the protected sector under communication and legitimate sensing constraints,
without requiring Eve's exact location.
Numerical results show that, for orthogonal frequency division multiplexing (OFDM),
the optimized allocation raises this ratio from {\boldmath$-4.9$}~dB under uniform power allocation to {\boldmath$6.6$}~dB,
indicating enhanced sensing privacy against Eve's estimation, whereas affine frequency division multiplexing (AFDM) and orthogonal
time frequency space (OTFS) yield marginal gains.
\end{abstract}


\section{Introduction}
\label{sec:Intro}
\IEEEPARstart{I}{ntegrated} sensing and communication (ISAC) enables wireless networks to deliver data and sense their surroundings using shared spectrum, hardware, and transmitted signals \cite{liu_joint_2020,liu_integrated_2022,meng_cooperative_networks_2025}. Since ISAC signals are designed for reliable communication and accurate sensing, unauthorized receivers may also exploit them to intercept data and infer environmental information, raising both data privacy and sensing privacy concerns~\cite{su_integrating_2026,han_next-generation_2026}.

In particular, sensing privacy requires ISAC networks to protect information about the targets they sense.
A passive sensing eavesdropper (Eve) can use the direct transmission from the base station (BS) as a reference to estimate target
parameters from intercepted echoes, without cooperating with the BS. Sensing privacy designs therefore seek to impair Eve's sensing
performance while satisfying legitimate sensing and communication requirements.
Existing approaches primarily pursue this objective through beamforming and waveform design.
Zou et al.~\cite{zou_securing_2024} jointly optimize beamforming and artificial noise to maximize legitimate sensing mutual information
subject to constraints on communication quality and Eve's mutual information.
Jia et al.~\cite{jia_illegal_2025} and Zhou et al.~\cite{zhou_beamforming_2025} design beamforming that increases Eve's missed
detection probability and constrains Eve's sensing signal-to-noise ratio (SNR),
respectively, while meeting legitimate sensing and communication requirements.
Waveform design can also be applied to sensing privacy by reshaping the target response observed by Eve.
Han et al.~\cite{han_sensing-secure_2026} engineer the waveform's ambiguity function to introduce artificial ghost peaks into
Eve's range profile and use a dedicated filter to suppress them at the legitimate receiver.
Du et al.~\cite{du_securing_2026} shape the ambiguity function through amplitude and phase perturbations to reduce target detectability,
measured by the Kullback--Leibler divergence (KLD), while preserving legitimate sensing and communication performance.
Yang et al.~\cite{yang_joint_2026} combine artificial noise, reference distortion,
and ghost targets without requiring information about Eve's channel. Chen et al.~\cite{chen_sensing_2025} aim to confuse Eves
by strengthening returns from known scatterers, whose echoes the BS can cancel.
These designs mainly inhibit unauthorized sensing through Eve's received energy,
information, detection probability, or response shape. However, a passive Eve must reconstruct the sensing reference signal from
its reference channel, and how reconstruction errors affect Eve's estimation accuracy remains unclear.

The choice of sensing privacy metric depends on which aspect of Eve's sensing performance a design aims to degrade.
Metrics such as peak and integrated sidelobe levels characterize the sensing response,
and higher sidelobes at Eve may obscure weak target echoes and hinder target discrimination.
For legitimate sensing without considering sensing privacy, Liu et al. analyze and reduce the ranging sidelobes of random communication
signals through modulation and pulse shaping design \cite{liu_cp-ofdm_2025,liu_uncovering_2025}.
Such sidelobe shaping can be applied inversely to hinder Eve's target discrimination~\cite{han_sensing-secure_2026}.
For parameter estimation, the Cram\'er--Rao bound (CRB) lower-bounds the covariance of unbiased parameter estimates under a correctly
specified model \cite{stoica_music_1989}. In ISAC, Fang et al.~\cite{fang_optimal_2026} balance communication sum rate and the
CRB through beamforming design. Xia et al.~\cite{xia_joint_2026} derive joint location and velocity bounds for cell-free ISAC,
and Meng and Masouros \cite{meng_cooperative_2024} analyze cooperative localization CRBs versus the number of sensing nodes.
Sensing privacy designs have also adopted the CRB as the legitimate sensing metric \cite{jia_illegal_2025}.
In these legitimate sensing settings, the transmitted waveform is available to the receiver,
providing the basis for the corresponding CRB analyses.

Unlike the BS, Eve must infer the unknown transmitted waveform from its noisy reference channel and use it as its sensing reference,
making reference reconstruction part of the target estimation problem. Moreover,
lacking an accurate model of its reference channel, Eve needs to use an approximate model for target parameter estimation,
leading to an estimation problem under model misspecification. The misspecified CRB (mCRB) provides a framework for characterizing
estimation accuracy under this misspecification. For ISAC sensing privacy,
Valiulahi et al.\ \cite{valiulahi_physical_2026} employ private coding and impulsive noise,
deriving mCRB for a naive Eve unaware of the coding matrix and noise statistics.
Keskin et al.\ \cite{keskin_phase_privacy_2026} use mCRB to quantify how phase noise from the BS's shared oscillator and Eve's
independent oscillator contributes to the sensing performance gap between them.
For localization privacy, Zhang et al.\ \cite{zhang_privacy_delay_2024} compare artificial noise and artificial multipath using
mCRB and mean square error (MSE) bounds. These analyses characterize mismatch arising from signal perturbations or oscillator
impairments. However, with an imperfectly reconstructed sensing reference signal,
the effects of reference-channel model misspecification remain underexplored.
Moreover, since the BS and Eve observe the targets from different perspectives,
sensing privacy design can incorporate this geometric difference to degrade Eve's estimation accuracy while maintaining the BS's
sensing performance.

\begin{figure}[!t]
    \centering
    \includegraphics[width=\columnwidth]{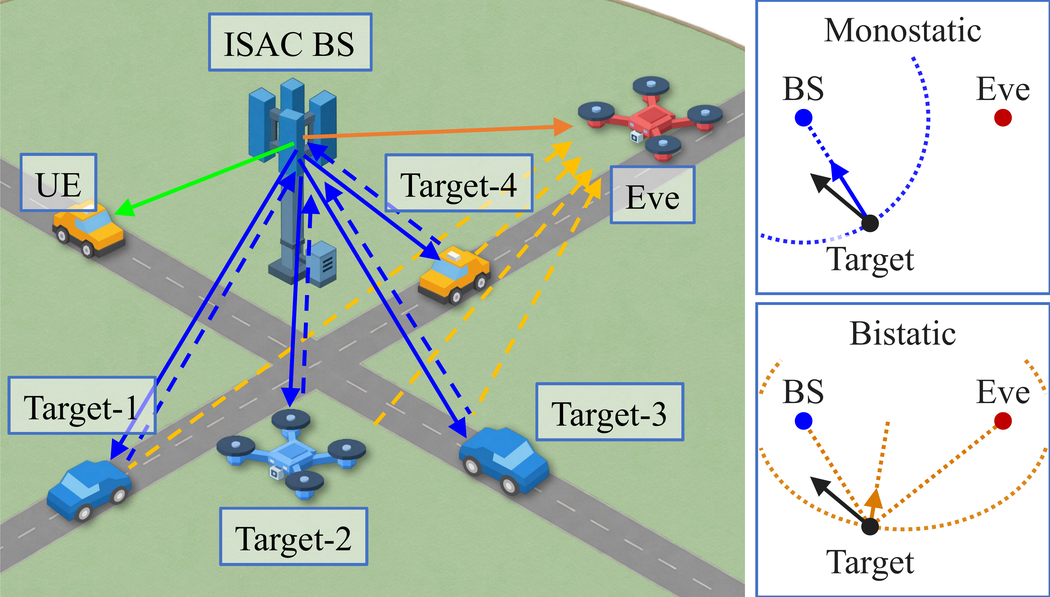}
    \caption{ISAC system with a BS, a user equipment (UE), four targets, and a passive Eve using a reference signal. The BS and Eve observe the same target with different delays and Doppler shifts owing to their monostatic and bistatic geometries. Inset arrows show target velocity (black) and its projections onto the target--BS line (blue) and the bistatic angle bisector (orange).}
    \label{fig:scenario_mod}
\end{figure}

In this paper, we address sensing privacy design under Eve's model misspecification,
accounting for the different viewing geometries of the monostatic BS and the bistatic Eve illustrated in Fig.~\ref{fig:scenario_mod}.
Guided by Eve's mCRB and the BS's CRB, we optimize data-domain power allocation over a protected sector in the sensing area without
requiring Eve's exact location. Our contributions are summarized as follows:

\begin{itemize}
    \item We develop an ISAC sensing privacy framework and signal models for a monostatic BS and a bistatic passive Eve, covering multiple targets and frames with delay--Doppler (DD) parameters. Within this framework, Eve first estimates its sensing reference signal from its reference channel, where diffuse non-line-of-sight (NLoS) scattering degrades the observations and causes reconstruction errors. Since Eve lacks an accurate model of its reference channel, we incorporate the resulting model misspecification into Eve's reference reconstruction and target estimation.
    \item We derive the BS's CRB and Eve's mCRB for joint estimation of all targets. For Eve, we determine the \textit{pseudo-true parameter} and eliminate the unknown waveform as a nuisance parameter. The analysis reveals how the second- and fourth-order TF moments of the transmitted waveform affect the BS and Eve bounds differently, and how Eve's reference channel quality affects its target~estimation.
    \item We propose a geometric method that defines the physical sensing regions of interest (ROIs) of Eve and the BS along with a protected sector. Eve's ROI is determined by thresholds on the signal-to-interference-plus-noise ratio (SINR) of the sensing reference signal and the SNR of target echoes. The BS's ROI is determined by identifying locations where target echoes are at least as strong at Eve as at the BS. Within their overlap, we determine the protected sector for sensing privacy design without requiring Eve's exact location.
    \item We use Eve's mCRB, the BS's CRB, and the protected sector to formulate a data-domain power allocation problem for multiple waveforms, including orthogonal frequency division multiplexing (OFDM), affine frequency division multiplexing (AFDM), and orthogonal time frequency space (OTFS). Evaluations at multiple Eve locations across the entire sensing area demonstrate sensing privacy gains over uniform power allocation, including locations outside the protected sector.
\end{itemize}

The rest of this paper is organized as follows. Section~\ref{sec:Models} introduces the sensing privacy framework and system
model. Section~\ref{sec:bounds_analysis} derives the BS CRB and Eve's mCRB for multi-target sensing.
Section~\ref{sec:roi_sig_opt} presents the ROI characterization, protected sector determination,
and data-domain power allocation optimization formulation. Section~\ref{sec:sim} provides numerical results,
and Section~\ref{sec:conclusion} concludes the paper.

$\operatorname{vec}(\cdot)$, $\operatorname{diag}(\cdot)$, and $\blkdiag(\cdot)$ denote columnwise vectorization,
diagonal extraction or formation, and block diagonal assembly, respectively.
$\otimes$ and $\odot$ denote Kronecker and elementwise products, and $\mathcal{CN}(\boldsymbol{\mu},\mathbf{C})$ denotes a proper
complex Gaussian distribution with mean $\boldsymbol{\mu}$ and covariance $\mathbf{C}$.
$|\cdot|$ denotes magnitude or set cardinality. $\mathbf{F}_Q$ and $\mathbf{I}_Q$ denote normalized discrete Fourier transform
and identity matrices of order $Q$, and $\mathbb{D}_L$ denotes the set of complex $L\times L$ diagonal matrices.

\section{Sensing Privacy Framework and System Model}
\label{sec:Models}

In this section, we introduce the sensing privacy framework and the transmitted, communication, and sensing signal models at the BS, the UE, and Eve.

\subsection{Proposed Sensing Privacy Framework}

Characterizing ISAC sensing privacy requires joint consideration of BS sensing,
Eve sensing, and BS--UE communication. We consider an ISAC system with one BS,
one UE,\footnote{The single-UE link model can be directly extended to multiuser downlink communication.} $K$ targets,
and one Eve whose presence is unknown to the BS. The BS transmits multiple ISAC frames for communication and sensing,
with power allocation designed to degrade a potential Eve's target DD estimation accuracy.
Eve passively observes these signals and attempts to sense the same target environment.
The considered scenario is illustrated in Fig.~\ref{fig:scenario_mod}.

In this scenario, we outline the four stages of the proposed sensing privacy framework.
First, the BS estimates target ranges, two-dimensional velocities, and angles through preliminary sensing and tracking.
Second, from these estimates, the BS constructs a potential Eve's ROI and its own ROI,
then determines a protected sector within their overlap. Third, the BS uses the target estimates to evaluate the BS CRB and Eve's
mCRB for multi-target DD estimation. Fourth, using these bounds, the BS optimizes data-domain power allocation to maximize the
worst-case sensing privacy over Eve locations in the protected sector, subject to BS CRB and communication rate~constraints.
Further, to facilitate analysis, we adopt the following assumptions \cite{du_securing_2026,han_sensing-secure_2026,yang_joint_2026}.

\begin{itemize}
    \item \textbf{A.1:} The BS knows the BS--UE channel and the Rician factor of the propagation environment, but not Eve's exact location. To characterize both ROIs, it uses nominal values for Eve's receiver noise variance.
    \item \textbf{A.2:} Eve knows the BS location, synchronization parameters, carrier frequency, and its reference channel's line-of-sight (LoS) response, but not the \mbox{transmitted waveform}.
    \item \textbf{A.3:} Eve knows the Rician factor of its reference channel and hence obtains the channel's long-term disturbance covariance from observations, while the dependence of this disturbance on the instantaneous transmitted waveform remains unknown.
    \item \textbf{A.4:} Eve has no prior information about the target parameters but knows the number of targets it has detected.
    \item \textbf{A.5:} Eve has sufficient spatial resources to separate its reference channel (direct BS signal) and surveillance channel (target echoes).
    \item \textbf{A.6:} As a passive sensing node, Eve is static or moves slowly, so its own Doppler shift is negligible.

\end{itemize}

\subsection{Transmitted Signal Model}

The ISAC BS transmits $F$ ISAC frames to jointly support communication and sensing.
The transmitted signal carries random data symbols and contains no pilot symbols.
Each frame occupies $M$ subcarriers with spacing $\Delta f$ and $N$ time slots.
A cyclic prefix (CP) of duration $T_{\mathrm{CP}}$ is prepended to each useful symbol of duration $T=1/\Delta f$,
giving a full CP structure with actual symbol interval $T_{\mathrm s}=T+T_{\mathrm{CP}}$.
Therefore, each frame contains $L\triangleq MN$ useful time--frequency (TF) samples.
The transmitted TF signal matrix is
\begin{equation}
\mathbf{X}_{\mathrm{TF}}=\mathbf{U}\mathbf{S}_{\mathrm{D}}
=\mathbf{U}\mathbf{W}_{\mathrm{D}}\mathbf{S}
\in\mathbb{C}^{L\times F},
\label{equ:sig_mod}
\end{equation}%
where $\mathbf{S}\in\mathbb{C}^{L\times F}$ denotes the data symbol matrix in the modulation's data domain.
Its entries are independent and identically distributed (i.i.d.) across symbols and frames,
satisfying $\mathbb{E}\{\mathbf{S}\}=\mathbf{0}$ and $\mathbb{E}\{\mathbf{S}\mathbf{S}^{H}\}=F\mathbf{I}_L$.

Data-domain power allocation is applied through the diagonal matrix $\mathbf{W}_{\mathrm{D}}=\operatorname{diag}(w_{\mathrm{D},1},\ldots,w_{\mathrm{D},L})$,
which is fixed across the $F$ frames and gives the weighted symbols $\mathbf{S}_{\mathrm{D}}=\mathbf{W}_{\mathrm{D}}\mathbf{S}\in\mathbb{C}^{L\times F}$.
The corresponding power allocation vector $\mathbf{p}_{\mathrm{D}}\triangleq[p_{\mathrm{D},1},\ldots,p_{\mathrm{D},L}]^T\in\mathbb{R}_{+}^{L\times1}$
has entries $p_{\mathrm{D},i}\triangleq|w_{\mathrm{D},i}|^2=\mathbb{E}\{|[\mathbf{S}_{\mathrm{D}}]_{i,f}|^2\}$ for every $f=1,\ldots,F$.

The unitary modulation matrix $\mathbf{U}\in\mathbb{C}^{L\times L}$ maps $\mathbf{S}_{\mathrm{D}}$ from the modulation's data
domain to the TF domain~\cite{liu_uncovering_2025,liu_cp-ofdm_2025}. Table~\ref{tab:waveform_matrices} summarizes the transforms
for OFDM, OTFS, and AFDM. In particular, for AFDM, $\mathbf{U}$ is the transform from the discrete affine Fourier transform (DAFT)
domain to the TF domain, and $\mathbf{C}_{1},\mathbf{C}_{2}\in\mathbb{C}^{M\times M}$ are diagonal chirp matrices with quadratic
phase.

Since the original symbols have unit power and $\mathbf{U}$ is unitary, the total transmit power budget $P_{\mathrm{tx}}$ of each frame satisfies
\begin{equation}
    \frac{1}{F}\mathbb{E}\!\left\{\left\|\mathbf{X}_{\mathrm{TF}}\right\|_F^2\right\}
    =
    \operatorname{Tr}\!\left(\mathbf{W}_{\mathrm{D}}^{H}\mathbf{W}_{\mathrm{D}}\right)
    =
    \sum\nolimits_{i=1}^{L}p_{\mathrm{D},i}
    {=P_{\mathrm{tx}}.}
    \label{equ:power_budget}
\end{equation}
Accordingly, all frames share the TF covariance $\mathbf{R}_x\triangleq F^{-1}\mathbb{E}\{\mathbf{X}_{\mathrm{TF}}\mathbf{X}_{\mathrm{TF}}^H\}=\mathbf{U}\operatorname{diag}(\mathbf{p}_{\mathrm{D}})\mathbf{U}^{H}\in\mathbb{C}^{L\times L}$,
with second-order TF moment profile $\mathbf{q}_{x}^{(2)}\triangleq\operatorname{diag}(\mathbf{R}_x)$.

\begin{table}[!t]
    \centering

    \caption{Data Domains and Modulation Matrices}
    \label{tab:waveform_matrices}
    \renewcommand{\arraystretch}{1.25}
    \begin{tabular}{@{}lcc@{}}
        \toprule
        Waveform
        & {\renewcommand{\arraystretch}{1}\begin{tabular}{@{}c@{}}Data\\domain\end{tabular}}
        & {\renewcommand{\arraystretch}{1}\begin{tabular}{@{}c@{}}Transform matrix $\mathbf{U}$\\to TF domain\end{tabular}} \\
        \midrule
        OFDM & TF & $\mathbf{I}_{L}$ \\
        OTFS & DD & $\mathbf{F}_{N}^{H}\otimes\mathbf{F}_{M}$ \\
        AFDM & DAFT--time & $\mathbf{I}_{N}\otimes[\mathbf{F}_{M}(\mathbf{C}_{2}\mathbf{F}_{M}\mathbf{C}_{1})^{H}]$ \\
        \bottomrule
    \end{tabular}
\end{table}

\subsection{Communication Signal Model}

The ISAC BS communicates with the UE over a Rician channel~\cite{su_secure_2022}.
After the UE compensates the common phase of each frame and under a block-fading approximation~\cite{hassibi_training_2003},
its TF matrix $\mathbf H_{\mathrm c,\mathrm{TF}}\in\mathbb C^{L\times L}$ remains fixed over $F$ frames and is modeled as
\begin{equation}
\mathbf{H}_{\mathrm{c},\mathrm{TF}}
=\frac{\alpha_{\mathrm c}}{\sqrt{\kappa_{\mathrm c}+1}}\left[
\sqrt{\kappa_{\mathrm c}}\,
\mathbf{H}_{\mathrm{c},\mathrm{TF},\mathrm{LoS}}
+\operatorname{diag}\!\left(\mathbf h_{\mathrm{c},\mathrm{NLoS}}\right)\right],
\end{equation}
where $\alpha_{\mathrm c}$ and $\kappa_{\mathrm c}$ are the channel coefficient and Rician factor,
respectively, and the NLoS vector $\mathbf h_{\mathrm{c},\mathrm{NLoS}}\in\mathbb C^{L\times1}$ has i.i.d.\ $\mathcal{CN}(0,1)$
entries independent of the symbols and noise. The normalized LoS response $\mathbf{H}_{\mathrm{c},\mathrm{TF},\mathrm{LoS}}\in\mathbb C^{L\times L}$
is
\begin{equation}
\mathbf{H}_{\mathrm{c},\mathrm{TF},\mathrm{LoS}}
=\left(\mathbf I_N\otimes\mathbf F_M\right)
\mathbf\Delta_L^{\nu_{\mathrm c}}\mathbf\Pi_L^{\tau_{\mathrm c}}
\left(\mathbf I_N\otimes\mathbf F_M^H\right),
\end{equation}
where the normalized delay and Doppler of the LoS path are
\begin{equation}
\tau_{\mathrm c}\triangleq\frac{\widetilde\tau_{\mathrm c}}{\delta_\tau},\qquad
\nu_{\mathrm c}\triangleq\frac{\widetilde\nu_{\mathrm c}}{\delta_\nu},\qquad
\delta_\tau=\frac{1}{M\Delta f},\quad
\delta_\nu=\frac{1}{NT_{\mathrm s}},
\end{equation}
where $\widetilde\tau_{\mathrm c}$ and $\widetilde\nu_{\mathrm c}$ are the physical delay and Doppler,
with the same normalization used for sensing. Removing each sufficiently long CP gives the circular delay operator $\mathbf\Pi_L^{\tau_{\mathrm c}}\in\mathbb C^{L\times L}$:
\begin{equation}
\mathbf\Pi_L^{\tau_{\mathrm c}}\triangleq
\mathbf I_N\otimes\left[
\mathbf F_M^H\operatorname{diag}\!\left(
e^{-j2\pi m\tau_{\mathrm c}/M}\right)_{m=0}^{M-1}\mathbf F_M
\right].
\end{equation}
Taking the first useful sample as time zero, the Doppler matrix $\mathbf\Delta_L^{\nu_{\mathrm c}}\in\mathbb C^{L\times L}$ has diagonal entries \cite{keskin_mimo-ofdm_2021}
\begin{subequations}
\begin{align}
\left[\mathbf\Delta_L^{\nu_{\mathrm c}}\right]_{nM+q+1,nM+q+1}
&=e^{j2\pi\widetilde\nu_{\mathrm c}nT_{\mathrm s}}
e^{j2\pi\widetilde\nu_{\mathrm c}qT/M}\\
&\approx e^{j2\pi\widetilde\nu_{\mathrm c}nT_{\mathrm s}}
=e^{j2\pi\nu_{\mathrm c}n/N},
\end{align}
\end{subequations}
where $q=0,\ldots,M-1$ indexes the useful samples of symbol $n\in\{0,\ldots,N-1\}$,
within which the Doppler phase variation is assumed to be negligible~\cite{keskin_impact_2023}.
Accordingly, the UE receives the $F$ frames as
\begin{equation}
\mathbf Y_{\mathrm{c},\mathrm{TF}}
=\mathbf H_{\mathrm{c},\mathrm{TF}}\mathbf X_{\mathrm{TF}}
+\mathbf N_{\mathrm{c},\mathrm{TF}}\in\mathbb C^{L\times F},
\end{equation}
where $\mathbf N_{\mathrm{c},\mathrm{TF}}$ has i.i.d.\ $\mathcal{CN}(0,\sigma_{\mathbf n_{\mathrm{c},\mathrm{TF}}}^2)$ entries
across bins and frames. With channel knowledge at the UE and covariance $\mathbf R_x$,
the Gaussian-input rate metric is
\begin{equation}
R_{\mathrm c}(\mathbf p_{\mathrm D})
=\frac{T}{LT_{\mathrm s}}\log_2\det\!\left(
\mathbf I_L+
\frac{\mathbf H_{\mathrm{c},\mathrm{TF}}\mathbf R_x
\mathbf H_{\mathrm{c},\mathrm{TF}}^H}
{\sigma_{\mathbf n_{\mathrm{c},\mathrm{TF}}}^2}
\right).
\label{equ:comm_rate_power}
\end{equation}
The factor $T/T_{\mathrm s}$ accounts for CP overhead.
\par

\subsection{Legitimate Monostatic Sensing Signal Model}

While providing communication services to the UE, the ISAC BS simultaneously performs monostatic sensing of targets in the surrounding
environment. In the BS sensing channel, the TF-domain received signal is modeled as \cite{raviteja_orthogonal_2019}
\begin{equation}
\mathbf{Y}_{\mathrm{BS}}
=
\mathbf{H}_{\mathrm{BS,s}}\space
\mathbf{X}_{\mathrm{TF}}
+
\mathbf{N}_{\mathrm{BS},\mathrm{s}}\in\mathbb{C}^{L\times F},
\label{equ:sensing_rec_signal_BS}
\end{equation}%
where $\mathbf{N}_{\mathrm{BS},\mathrm{s}}\in\mathbb{C}^{L\times F}$ has i.i.d.\ entries $[\mathbf{N}_{\mathrm{BS},\mathrm{s}}]_{i,f}\sim\mathcal{CN}(0,\sigma^2_{\mathbf{n}_{\mathrm{BS},\mathrm{s}}})$.
The aggregate sensing response $\mathbf{H}_{\mathrm{BS,s}}$ remains fixed over the $F$ frames and is modeled as
\begin{equation}
\mathbf{H}_{\mathrm{BS,s}}
    =\sum\nolimits_{k=1}^{K}\alpha_{\mathrm{BS,s},k}
    \mathbf{D}(\tau_{\mathrm{BS,s},k},\nu_{\mathrm{BS,s},k})\in\mathbb{C}^{L\times L},
\end{equation}%
where $\alpha_{\mathrm{BS,s},k}$ is the complex channel coefficient of the $k$th target,
accounting for the round-trip path loss and target radar cross section (RCS).
Moreover, $\tau_{\mathrm{BS,s},k}$ and $\nu_{\mathrm{BS,s},k}$ denote the normalized round-trip delay and Doppler of target $k$,
respectively, and
\begin{equation}
\mathbf{D}(\tau,\nu)\triangleq\operatorname{diag}\!\left\{
\operatorname{vec}\!\left(
\boldsymbol{\psi}_{M}^{H}(\tau)\boldsymbol{\phi}_{N}(\nu)
\right)\right\}\in\mathbb{C}^{L\times L},
\end{equation}%
where $\boldsymbol{\psi}_{M}(\tau)\triangleq\mathbf{u}_{M}(\tau)$ and $\boldsymbol{\phi}_{N}(\nu)\triangleq\mathbf{u}_{N}(\nu)$
are the normalized delay and Doppler row vectors, with $\mathbf{u}_Q(\omega)\triangleq[1,e^{j2\pi\omega/Q},\ldots,e^{j2\pi(Q-1)\omega/Q}]$.

Across the $F$ frames, the complex channel coefficient, delay, and Doppler of each target are deterministic and fixed,
i.e., the interframe Doppler phase is neglected for analytical simplicity.
The $F$ frames thus accumulate SNR, whereas the Doppler aperture is provided by the $N$ slots within each frame.

Based on the BS signal model, we collect the complex channel coefficients, delays, and Doppler shifts of all $K$ targets in $\mathbf{H}_{\mathrm{BS,s}}$ into the joint BS parameter vector
\begin{equation}
\label{equ:bs_theta}
    \boldsymbol{\theta}_{\mathrm{BS}}
    \triangleq\left[\boldsymbol{\theta}_{\mathrm{BS},1}^{T},\boldsymbol{\theta}_{\mathrm{BS},2}^{T},\ldots,\boldsymbol{\theta}_{\mathrm{BS},K}^{T}\right]^T\in\mathbb{R}^{4K\times1},
\end{equation}%
where $\boldsymbol{\theta}_{\mathrm{BS},k}\triangleq[\Re\{\alpha_{\mathrm{BS,s},k}\},\Im\{\alpha_{\mathrm{BS,s},k}\},\tau_{\mathrm{BS,s},k},\nu_{\mathrm{BS,s},k}]^T\in\mathbb{R}^{4\times1}$
collects the parameters of the $k$th target.\par

\subsection{Eve Sensing Signal Model}

As a non-cooperating receiver, Eve attempts passive bistatic sensing of targets in the scenario using the BS's transmitted signal.
In Eve's surveillance channel, the TF-domain received signal is modeled as
\begin{equation}
\mathbf{Y}_{\mathrm{E},\mathrm{s}}
=
\mathbf{H}_{\mathrm{E,s}}\space
\mathbf{X}_{\mathrm{TF}}
+
\mathbf{N}_{\mathrm{E},\mathrm{s}}\mathrel{\in}\mathbb{C}^{L\times F},
\end{equation}%
where the noise entries are i.i.d.\ $\mathcal{CN}(0,\sigma^2_{\mathbf{n}_{\mathrm{E},\mathrm{s}}})$.
Similar to that at the BS, the aggregate sensing response $\mathbf{H}_{\mathrm{E,s}}$ remains fixed over the same $F$ frames
and is modeled as
\begin{equation}
\mathbf{H}_{\mathrm{E,s}}
    =\sum\nolimits_{k=1}^{K}\alpha_{\mathrm{E,s},k}
    \mathbf{D}(\tau_{\mathrm{E,s},k},\nu_{\mathrm{E,s},k})\in\mathbb{C}^{L\times L},
\end{equation}%
where $\alpha_{\mathrm{E,s},k}$ is the complex bistatic channel coefficient of the $k$th target,
accounting for the path loss and target RCS. Moreover, $\tau_{\mathrm{E,s},k}$ and $\nu_{\mathrm{E,s},k}$ denote the normalized
delay and Doppler of target $k$, respectively.
\begin{remark}
\normalfont
\label{rem:dd_asymmetry}As illustrated in Fig.~\ref{fig:scenario_mod}, the monostatic BS and the bistatic Eve generally observe different DD parameters, and hence different DD-domain coupling among targets, which depends on their relative delays and Dopplers. An exception is the very unlikely symmetric case in which all targets lie on and move along the perpendicular bisector of the BS--Eve baseline. Therefore, this DD coupling asymmetry is applicable to sensing privacy design in a broad range of geometries.
\end{remark}

In addition, since Eve does not know the transmitted signal, it needs to extract a sensing reference signal through its BS--Eve
reference channel. Over the $F$ frames, the reference signal received by Eve is given by
\begin{equation}
\mathbf{Y}_{\mathrm{E},\mathrm{r}}
=
{\mathbf{H}_{\mathrm{E,r}}\odot}
\mathbf{X}_{\mathrm{TF}}
+
\mathbf{N}_{\mathrm{E},\mathrm{r}}\mathrel{\in}\mathbb{C}^{L\times F},
\label{equ:sensing_rec_signal_E}
\end{equation}%
where the noise entries are i.i.d.\ $\mathcal{CN}(0,\sigma^2_{\mathbf{n}_{\mathrm{E},\mathrm{r}}})$.
Since this channel is a direct link from the BS, we model it as Rician with LoS and NLoS components,
so that the $f$th column of Eve's reference channel matrix $\mathbf{H}_{\mathrm{E,r}}\triangleq[\mathbf{h}_{\mathrm{E,r}}^{(1)},\ldots,\mathbf{h}_{\mathrm{E,r}}^{(F)}]\in\mathbb{C}^{L\times F}$
is
\begin{subequations}%
\begin{align}
\mathbf{h}_{\mathrm{E,r}}^{(f)}
&=\alpha_{\mathrm{E,r}}\Big(\sqrt{\frac{\kappa_{\mathrm{e}}}{\kappa_{\mathrm{e}}+1}}\mathbf{h}_{\mathrm{E,r,LoS}}+\sqrt{\frac{1}{\kappa_{\mathrm{e}}+1}}\mathbf{h}_{\mathrm{E,r,NLoS}}^{(f)}\Big)\\
&\mathrel{=}g_{\mathrm{E,r}}^{\mathrm{L}}\mathbf{h}_{\mathrm{E,r,LoS}}+g_{\mathrm{E,r}}^{\mathrm{N}}\mathbf{h}_{\mathrm{E,r,NLoS}}^{(f)}\in\mathbb{C}^{L},
\end{align}%
\end{subequations}
where $f=1,\ldots,F$ indexes frames, $\alpha_{\mathrm{E,r}}>0$ is the path loss amplitude,
$\kappa_{\mathrm{e}}$ is the Rician factor, and $g_{\mathrm{E,r}}^{\mathrm{L}}$ and $g_{\mathrm{E,r}}^{\mathrm{N}}$ are the resulting
LoS and NLoS amplitudes.

The TF phase response of the LoS path $\mathbf{h}_{\mathrm{E,r,LoS}}=\operatorname{vec}\big(\boldsymbol{\psi}_{M}^{H}(\tau_{\mathrm{E,r}})\boldsymbol{\phi}_{N}(\nu_{\mathrm{E,r}})\big)$
depends only on the normalized LoS delay $\tau_{\mathrm{E,r}}$ and Doppler $\nu_{\mathrm{E,r}}$ and is therefore common to all
frames. The constant phase of the LoS path is absorbed into Eve's complex target coefficients without affecting delay or Doppler
estimation. In contrast, the NLoS matrix $\mathbf{H}_{\mathrm{E,r,NLoS}}\triangleq[\mathbf{h}_{\mathrm{E,r,NLoS}}^{(1)},\ldots,\mathbf{h}_{\mathrm{E,r,NLoS}}^{(F)}]\in\mathbb{C}^{L\times F}$
has $\mathcal{CN}(0,1)$ entries~\cite{han_sensing-secure_2026}, assumed independent across TF bins and frames.

Eve then compensates for the LoS delay and Doppler with $\mathbf H_{\mathrm{E,r,LoS}}\triangleq\operatorname{diag}(\mathbf h_{\mathrm{E,r,LoS}})\in\mathbb C^{L\times L}$, which yields
\begin{subequations}\label{equ:sensing_ref_signal_E}
\begin{align}
\widehat{\mathbf Y}_{\mathrm{E,r}} &\mathrel{=}\mathbf H_{\mathrm{E,r,LoS}}^{H}\mathbf Y_{\mathrm{E,r}}\label{equ:sensing_ref_signal_E_compensation}\\
&=
g_{\mathrm{E,r}}^{\mathrm{L}}\mathbf{X}_{\mathrm{TF}}
+
g_{\mathrm{E,r}}^{\mathrm{N}}(\mathbf{G}\odot\mathbf{X}_{\mathrm{TF}})
+
\widetilde{\mathbf{N}}_{\mathrm{E},\mathrm{r}}\in\mathbb{C}^{L\times F},
\label{equ:sensing_ref_signal_E_expansion}
\end{align}%
\end{subequations}%
where
\begin{equation}
\label{equ:eve_reference_components}
\mathbf{G}\triangleq\mathbf{H}_{\mathrm{E,r,LoS}}^H\mathbf{H}_{\mathrm{E,r,NLoS}},\quad
\widetilde{\mathbf{N}}_{\mathrm{E},\mathrm{r}}\triangleq\mathbf{H}_{\mathrm{E,r,LoS}}^H\mathbf{N}_{\mathrm{E},\mathrm{r}}.
\end{equation}%
Since the LoS entries have unit modulus, the entries of $\mathbf{G}$ and $\widetilde{\mathbf{N}}_{\mathrm{E},\mathrm{r}}$ remain
i.i.d.\ $\mathcal{CN}(0,1)$ and $\mathcal{CN}(0,\sigma^2_{\mathbf{n}_{\mathrm{E},\mathrm{r}}})$,
respectively.

We then formulate Eve's joint signal model by vertically stacking the surveillance signal and the compensated reference signal,
\begin{equation}
\label{equ:est_sig_mod_E}
\mathbf{Y}_{\mathrm{E}}\triangleq
\begin{bmatrix}\mathbf{Y}_{\mathrm{E},\mathrm{s}}\\
\widehat{\mathbf{Y}}_{\mathrm{E},\mathrm{r}}\end{bmatrix}
=\begin{bmatrix}\mathbf{H}_{\mathrm{E,s}}\\
g_{\mathrm{E,r}}^{\mathrm{L}}\mathbf{I}_L\end{bmatrix}
\mathbf{X}_{\mathrm{TF}}+\mathbf{E}_{\mathrm{E}}\mathrel{\in}\mathbb{C}^{2L\times F},
\end{equation}%
where the disturbance matrix $\mathbf{E}_{\mathrm{E}}$ is
\begin{equation}
\mathbf{E}_{\mathrm{E}}\triangleq
\bigl[\mathbf{N}_{\mathrm{E},\mathrm{s}}^{T},\,
\bigl(g_{\mathrm{E,r}}^{\mathrm{N}}(\mathbf{G}\odot\mathbf{X}_{\mathrm{TF}})
+\widetilde{\mathbf{N}}_{\mathrm{E},\mathrm{r}}\bigr)^{T}\bigr]^{T}\mathrel{\in}\mathbb{C}^{2L\times F},
\label{equ:eve_disturbance_matrix}
\end{equation}
where $\mathbf{N}_{\mathrm{E},\mathrm{s}}$ and $\mathbf{N}_{\mathrm{E},\mathrm{r}}$ are mutually independent and independent
of the data and NLoS terms. Note that both channels carry information about the unknown $\mathbf{X}_{\mathrm{TF}}$,
while target parameters enter only the surveillance channel.

\begin{remark}
\normalfont
\label{rem:nlos_misspecification}The NLoS term in~\eqref{equ:sensing_ref_signal_E_expansion} is weighted by the unknown waveform, so its covariance depends on the instantaneous TF bin powers. Without an explicit statistical model of this waveform-dependent NLoS contribution, Eve applies a fixed long-term disturbance covariance during joint target--waveform estimation, which causes model misspecification.
\end{remark}
Based on this signal model, we define Eve's target parameter vector as $\boldsymbol{\theta}_{\mathrm{E}}\triangleq[\boldsymbol{\theta}_{\mathrm{E},1}^{T},\ldots,\boldsymbol{\theta}_{\mathrm{E},K}^{T}]^{T}\in\mathbb{R}^{4K\times1}$,
where $\boldsymbol{\theta}_{\mathrm{E},k}\triangleq[\Re\{\alpha_{\mathrm{E,s},k}\},\Im\{\alpha_{\mathrm{E,s},k}\},\tau_{\mathrm{E,s},k},\nu_{\mathrm{E,s},k}]^{T}\in\mathbb{R}^{4\times1}$.

\section{BS CRB and Eve's mCRB Analysis}
\label{sec:bounds_analysis}

In this section, we derive the BS CRB and Eve's mCRB to evaluate their sensing performance.

\subsection{BS CRB Analysis}
\label{sec:bs_crb}

Since the BS knows its waveform, the CRB bounds its estimation accuracy for $\boldsymbol{\theta}_{\mathrm{BS}}$ in \eqref{equ:bs_theta}.
We characterize the ISAC BS's monostatic sensing performance by deriving the CRB conditioned on the transmitted signal matrix
$\mathbf{X}_{\mathrm{TF}}$ for joint target parameter estimation.\par For monostatic sensing at the BS,
the Slepian--Bangs formula~\cite{ortega_compact_2020,keskin_impact_2023} gives the conditional Fisher information matrix (FIM)
for joint estimation over $F$ frames, with entries
\begin{equation}
[\mathbf{J}_{\mathrm{BS},F}]_{(k,u),(\ell,v)}
=\frac{2}{\sigma^2_{\mathbf{n}_{\mathrm{BS},\mathrm{s}}}}
\Re\{\operatorname{Tr}\bigl(
\mathbf{T}_{\mathrm{BS},k,u}^H\mathbf{T}_{\mathrm{BS},\ell,v}
\mathbf{X}_{\mathrm{TF}}\mathbf{X}_{\mathrm{TF}}^H\bigr)\},
\label{equ:bs_joint_conditional_J}
\end{equation}%
where $[\cdot]_{(k,u),(\ell,v)}$ denotes the entry for parameter $u$ of target $k$ and parameter $v$ of target $\ell$, with $k,\ell\in\{1,\ldots,K\}$ and $u,v\in\mathcal{A}_{\mathrm{tar}}\triangleq\{\alpha_{\mathrm{R}},\alpha_{\mathrm{I}},\tau,\nu\}$. The derivatives of $\mathbf{H}_{\mathrm{BS,s}}$ with respect to the target parameters are%
\begin{subequations}%
\label{equ:bs_derivative_matrices}%
\begin{IEEEeqnarray}{l}
\mathbf{T}_{\mathrm{BS},k,\alpha_{\mathrm{R}}}
\triangleq\mathbf{D}_{\mathrm{BS},k},\quad
\mathbf{T}_{\mathrm{BS},k,\alpha_{\mathrm{I}}}
\triangleq j\mathbf{D}_{\mathrm{BS},k},
\IEEEeqnarraynumspace\\*
\mathbf{T}_{\mathrm{BS},k,\tau}
\triangleq\!\alpha_{\mathrm{BS,s},k}\mathbf{D}_{\mathrm{BS},k,\tau},\;
\mathbf{T}_{\mathrm{BS},k,\nu}
\triangleq\!\alpha_{\mathrm{BS,s},k}\mathbf{D}_{\mathrm{BS},k,\nu},
\IEEEeqnarraynumspace
\end{IEEEeqnarray}
\end{subequations}%
where $\mathbf{T}_{\mathrm{BS},k,u}\in\mathbb{D}_L$ are the target sensitivity matrices.
The matrix $\mathbf{D}_{\mathrm{BS},k}\triangleq\mathbf{D}(\tau_{\mathrm{BS,s},k},\nu_{\mathrm{BS,s},k})$ has delay and Doppler
derivatives $\mathbf{D}_{\mathrm{BS},k,\tau}\triangleq\partial\mathbf{D}_{\mathrm{BS},k}/\partial\tau_{\mathrm{BS,s},k}$ and
$\mathbf{D}_{\mathrm{BS},k,\nu}\triangleq\partial\mathbf{D}_{\mathrm{BS},k}/\partial\nu_{\mathrm{BS,s},k}$,
respectively.\par Replacing $\mathbf{X}_{\mathrm{TF}}\mathbf{X}_{\mathrm{TF}}^H$ in \eqref{equ:bs_joint_conditional_J} with its
expectation $F\mathbf{R}_x$, we define
\begin{equation}
[\widetilde{\mathbf{J}}_{\mathrm{BS},F}]_{(k,u),(\ell,v)}
\triangleq\frac{2F}{\sigma^2_{\mathbf{n}_{\mathrm{BS},\mathrm{s}}}}
\Re\!\left\{\operatorname{Tr}\!\bigl(
\mathbf{T}_{\mathrm{BS},k,u}^H\mathbf{T}_{\mathrm{BS},\ell,v}
\mathbf{R}_x\bigr)\right\},
\label{equ:bs_single_frame_J}
\end{equation}%
where $\mathbf{R}_x=\mathbf{U}\operatorname{diag}(\mathbf{p}_{\mathrm{D}})\mathbf{U}^H$ and $\mathbf{J}_{\mathrm{BS},F}\approx\widetilde{\mathbf{J}}_{\mathrm{BS},F}\in\mathbb{R}^{4K\times4K}$.
Therefore, for nonsingular FIMs,
\begin{equation}
\mathbf{CRB}_{\mathrm{BS},F}(\mathbf{X}_{\mathrm{TF}})
=\mathbf{J}_{\mathrm{BS},F}^{-1}
\approx\widetilde{\mathbf{J}}_{\mathrm{BS},F}^{-1}\in\mathbb{R}^{4K\times4K},
\label{equ:bs_CRB_all_def}
\end{equation}%
which we denote by $\mathbf{CRB}_{\mathrm{BS}}(\mathbf{p}_{\mathrm{D}})=\widetilde{\mathbf{J}}_{\mathrm{BS},F}^{-1}$.
Consequently, the BS CRB depends on $\mathbf{p}_{\mathrm{D}}$ and is used to formulate the BS sensing constraint of the data-domain
power allocation.

\subsection{Eve's Distributions and Pseudo-True Parameter}
\label{sec:eve_mcrb}

Eve performs passive sensing but, unlike the BS, does not know the transmitted waveform and must estimate it jointly with the
target parameters. Moreover, we use the mCRB to characterize Eve's target estimation accuracy under the fixed-covariance approximation
described in Remark~\ref{rem:nlos_misspecification}. In target parameter estimation,
the unknown entries of $\mathbf{X}_{\mathrm{TF}}$ are nuisance parameters,
denoted in real form by $\boldsymbol{\xi}_{\mathrm{E},F}\triangleq[\Re\{\operatorname{vec}(\mathbf{X}_{\mathrm{TF}})\}^{T},\Im\{\operatorname{vec}(\mathbf{X}_{\mathrm{TF}})\}^{T}]^{T}\in\mathbb{R}^{2LF\times1}$.
The joint parameter vector is $\boldsymbol{\vartheta}_{\mathrm{E},F}\triangleq[\boldsymbol{\theta}_{\mathrm{E}}^{T},\boldsymbol{\xi}_{\mathrm{E},F}^{T}]^{T}\in\mathbb{R}^{(4K+2LF)\times1}$.

Joint estimation over all $F$ frames uses the stacked observation vector
\begin{equation}
\mathbf{y}_{\mathrm{E},F}\triangleq
\bigl[\operatorname{vec}(\mathbf{Y}_{\mathrm{E},\mathrm{s}})^{T},
\operatorname{vec}(\widehat{\mathbf{Y}}_{\mathrm{E},\mathrm{r}})^{T}\bigr]^{T}
\in\mathbb{C}^{2LF\times1}.
\label{equ:eve_joint_observation}
\end{equation}
The true conditional probability density function (PDF) of $\mathbf{y}_{\mathrm{E},F}$ given $\mathbf{X}_{\mathrm{TF}}$ is
\begin{equation}
p_{\mathrm{t},F}(\mathbf{y}_{\mathrm{E},F}\mid\mathbf{X}_{\mathrm{TF}})\mathrel{=}\mathcal{CN}\!\left(\mathbf{y}_{\mathrm{E},F};\,
\boldsymbol{\mu}_{\mathrm{E},F},
\mathbf{C}_{\mathrm{E},F}(\mathbf{X}_{\mathrm{TF}})\right),
\label{equ:p_t_eve}
\end{equation}%
where $\boldsymbol{\mu}_{\mathrm{E},F}(\boldsymbol{\vartheta}_{\mathrm{E},F})\triangleq\mathbf{A}_F\operatorname{vec}(\mathbf{X}_{\mathrm{TF}})$,
with \mbox{$\mathbf{A}_F\triangleq\bigl[(\mathbf{I}_F\otimes\mathbf{H}_{\mathrm{E,s}})^T,\,g_{\mathrm{E,r}}^{\mathrm{L}}\mathbf{I}_{LF}\bigr]^T\in\mathbb{C}^{2LF\times LF}$}.
The true covariance $\mathbf{C}_{\mathrm{E},F}\in\mathbb{C}^{2LF\times2LF}$ based on \eqref{equ:eve_disturbance_matrix} is
\begin{multline}
\mathbf{C}_{\mathrm{E},F}(\mathbf{X}_{\mathrm{TF}})
\triangleq\blkdiag\!\Bigl(\sigma^2_{\mathbf{n}_{\mathrm{E},\mathrm{s}}}\mathbf{I}_{LF},\\
\sigma^2_{\mathbf{n}_{\mathrm{E},\mathrm{r}}}\mathbf{I}_{LF}
+|g_{\mathrm{E,r}}^{\mathrm{N}}|^2
\operatorname{diag}(|\operatorname{vec}(\mathbf{X}_{\mathrm{TF}})|^2)\Bigr).
\label{equ:eve_true_cov_frame}
\end{multline}%
Note that the reference covariance in \eqref{equ:eve_true_cov_frame} depends on the instantaneous TF bin powers in all $F$ frames.

Under Assumptions~A.2 and A.3, Eve correctly models the mean as $\boldsymbol{\mu}_{\mathrm{E},F}(\boldsymbol{\vartheta}_{\mathrm{E},F})$
with unknown $\boldsymbol{\vartheta}_{\mathrm{E},F}$ but replaces this reference covariance with a fixed $\mathbf{I}_F\otimes\mathbf{\Lambda}$,
where $\mathbf{\Lambda}$ is the long-term covariance of NLoS scattering and noise obtained by Eve.
This replacement is the model misspecification described in Remark~\ref{rem:nlos_misspecification}.
Hence, Eve's working PDF is
\begin{equation}
p_{\mathrm{w},F}(\mathbf{y}_{\mathrm{E},F};\boldsymbol{\vartheta}_{\mathrm{E},F})\mathrel{=}\mathcal{CN}\!\left(\mathbf{y}_{\mathrm{E},F};\,
\boldsymbol{\mu}_{\mathrm{E},F}(\boldsymbol{\vartheta}_{\mathrm{E},F}),
\widetilde{\mathbf{C}}_{\mathrm{E},F}\right),
\label{equ:est_sig_w_mod_E}
\end{equation}%
where the fixed working covariance is $\widetilde{\mathbf{C}}_{\mathrm{E},F}\triangleq\blkdiag\!\bigl(\sigma^2_{\mathbf{n}_{\mathrm{E},\mathrm{s}}}\mathbf{I}_{LF},\mathbf{I}_F\otimes\mathbf{\Lambda}\bigr)\in\mathbb{C}^{2LF\times2LF}$.
The Kronecker structure $\mathbf{I}_F\otimes\mathbf{\Lambda}$ follows from identical power statistics across independent frames.
Notably, Eve obtains only the long-term average $\mathbf{\Lambda}$ from observations and does not know how the underlying covariance
depends on $\mathbf{X}_{\mathrm{TF}}$. In contrast, given a prescribed potential Eve location,
the BS knows this dependence and, from $\alpha_{\mathrm{E,r}}$, $\kappa_{\mathrm e}$,
the nominal $\sigma^2_{\mathbf{n}_{\mathrm{E},\mathrm{r}}}$, and $\mathbf{q}_{x}^{(2)}$,
can reproduce $\mathbf{\Lambda}\triangleq\sigma^2_{\mathbf{n}_{\mathrm{E},\mathrm{r}}}\mathbf{I}_L+|g_{\mathrm{E,r}}^{\mathrm{N}}|^2\operatorname{diag}(\mathbf{q}_{x}^{(2)})\in\mathbb{R}^{L\times L}$
and evaluate both $p_{\mathrm{t},F}$ and $p_{\mathrm{w},F}$ for sensing privacy analysis and design.

For mCRB analysis, we determine the pseudo-true parameter from the true and working distributions as
\begin{equation}
\boldsymbol{\vartheta}_{\mathrm{E},F}^{\star}\triangleq
\arg\min_{\boldsymbol{\vartheta}_{\mathrm{E},F}}
\operatorname{KLD}\!\left\{p_{\mathrm{t},F}\,\middle\|\,p_{\mathrm{w},F}\right\}.
\label{equ:app_theta_star_KL}
\end{equation}%
The pseudo-true parameter minimizes the KLD between the true and working distributions~\cite{ma_mcrb_mse_2026,white_maximum_1982}
and serves as the local mCRB evaluation point. The following proposition identifies Eve's pseudo-true parameter and possible
convergence points under different conditions of Eve's reference channel.

\begin{proposition}
\label{proposition:min_KLD}
Let $\boldsymbol{\vartheta}_{\mathrm{E},F,0}$ and $\mathbf{X}_{\mathrm{TF},0}$ denote the true joint parameter vector and transmitted
signal matrix, respectively, and let $\mathcal{S}$ denote the set of TF bins where $\mathbf{X}_{\mathrm{TF},0}$ is nonzero in
at least one frame. Suppose that $\widetilde{\mathbf{C}}_{\mathrm{E},F}\succ\mathbf{0}$ and that the surveillance mean $\mathbf{H}_{\mathrm{E,s}}(\boldsymbol{\theta}_{\mathrm{E}})\mathbf{X}_{\mathrm{TF},0}$
uniquely determines $\boldsymbol{\theta}_{\mathrm{E}}$ up to \mbox{target ordering}.
\begin{enumerate}[\IEEElabelindent=0pt\IEEEsetlabelwidth{(ii)}]
\item[(i)] If $g_{\mathrm{E,r}}^{\mathrm{L}}\neq0$, then \eqref{equ:app_theta_star_KL} has the solution $\boldsymbol{\vartheta}_{\mathrm{E},F}^{\star}=\boldsymbol{\vartheta}_{\mathrm{E},F,0}$,
unique up to \mbox{target ordering}. In particular, $\mathbf{X}_{\mathrm{TF}}^{\star}=\mathbf{X}_{\mathrm{TF},0}$ and $\boldsymbol{\theta}_{\mathrm{E}}^{\star}=\boldsymbol{\theta}_{\mathrm{E},0}$.
\item[(ii)] If $g_{\mathrm{E,r}}^{\mathrm{L}}=0$, i.e., $\kappa_{\mathrm{e}}=0$,
then every $\boldsymbol{\theta}_{\mathrm{E}}$ with $[\mathbf{H}_{\mathrm{E,s}}(\boldsymbol{\theta}_{\mathrm{E}})]_{l,l}\neq0$
for all $l\in\mathcal{S}$, paired with a suitable transmitted signal matrix,
minimizes \eqref{equ:app_theta_star_KL}. Hence $\boldsymbol{\theta}_{\mathrm{E}}$ is not identifiable.
\end{enumerate}
\end{proposition}
\begin{proof}
See Appendix~\ref{app:proposition1}.
\end{proof}
Part~(i) of Proposition~\ref{proposition:min_KLD} implies that the pseudo-true and true target parameters are identical.
Hence, Eve's MSE lower bound reduces to its mCRB alone, without an additional squared-bias term~\cite{ma_mcrb_mse_2026,keskin_phase_privacy_2026}.
Part~(ii) arises because the NLoS term has zero mean for any transmitted waveform and thus conveys no waveform information through
the reference mean. Coupling between the unknown waveform and target parameters leads to multiple minimizers of \eqref{equ:app_theta_star_KL}.
Therefore, under this fixed-covariance working model and reference--surveillance passive sensing model,
a nonzero LoS reference component is necessary for Eve to identify the target parameters.

\subsection{Curvature and Score Covariance Matrices at Eve}

Based on \eqref{equ:est_sig_w_mod_E}, Eve's working PDF is
\begin{equation}
p_{\mathrm{w},F}=\frac{\exp\bigl(-[\mathbf{y}_{\mathrm{E},F}-\boldsymbol{\mu}_{\mathrm{E},F}]^H\widetilde{\mathbf{C}}_{\mathrm{E},F}^{-1}[\mathbf{y}_{\mathrm{E},F}-\boldsymbol{\mu}_{\mathrm{E},F}]\bigr)}{\pi^{2LF}\det\widetilde{\mathbf{C}}_{\mathrm{E},F}}.
\label{equ:eve_working_pdf_explicit}
\end{equation}
Taking the natural logarithm gives Eve's working log likelihood for joint target and waveform estimation,
\begin{multline}
\ell_{\mathrm{w},F}(\boldsymbol{\vartheta}_{\mathrm{E},F})=-2LF\log\pi-\log\det\widetilde{\mathbf{C}}_{\mathrm{E},F}\\
\shoveleft{{}-[\mathbf{y}_{\mathrm{E},F}-\boldsymbol{\mu}_{\mathrm{E},F}(\boldsymbol{\vartheta}_{\mathrm{E},F})]^H\widetilde{\mathbf{C}}_{\mathrm{E},F}^{-1}[\mathbf{y}_{\mathrm{E},F}-\boldsymbol{\mu}_{\mathrm{E},F}(\boldsymbol{\vartheta}_{\mathrm{E},F})].}
\label{equ:eve_working_loglikelihood}
\end{multline}%
To describe how a local parameter perturbation changes $\ell_{\mathrm{w},F}$ in \eqref{equ:eve_working_loglikelihood} to first order, we define the \emph{score function} as
\begin{equation}
\boldsymbol{\eta}_{\mathrm{E},F}
\triangleq\frac{\partial\ell_{\mathrm{w},F}}{\partial\boldsymbol{\vartheta}_{\mathrm{E},F}}
=2\Re\!\left\{\mathbf{B}_F^H\widetilde{\mathbf{C}}_{\mathrm{E},F}^{-1}
[\mathbf{y}_{\mathrm{E},F}-\boldsymbol{\mu}_{\mathrm{E},F}(\boldsymbol{\vartheta}_{\mathrm{E},F})]\right\},
\label{equ:eve_score_from_likelihood}
\end{equation}%
where $\mathbf{B}_F\triangleq\partial\boldsymbol{\mu}_{\mathrm{E},F}/\partial\boldsymbol{\vartheta}_{\mathrm{E},F}^{T}$ is the joint mean Jacobian.

At $\boldsymbol{\vartheta}_{\mathrm{E},F}^{\star}$ and for fixed $\mathbf{X}_{\mathrm{TF}}$, the mean negative curvature of \eqref{equ:eve_working_loglikelihood} and the second moment of \eqref{equ:eve_score_from_likelihood} under the true distribution give the mCRB matrices~\cite{ma_mcrb_mse_2026}%
\begin{subequations}%
\label{equ:eve_frame_JK_def}%
\begin{align}
\mathbf{J}_{\mathrm{E},F}
&=2\Re\!\left\{\mathbf{B}_F^H\widetilde{\mathbf{C}}_{\mathrm{E},F}^{-1}\mathbf{B}_F\right\},
\label{equ:J_BCB_form}\\
\mathbf{K}_{\mathrm{E},F}
&=2\Re\!\left\{\mathbf{B}_F^H\widetilde{\mathbf{C}}_{\mathrm{E},F}^{-1}
\mathbf{C}_{\mathrm{E},F}(\mathbf{X}_{\mathrm{TF}})
\widetilde{\mathbf{C}}_{\mathrm{E},F}^{-1}\mathbf{B}_F\right\},
\label{equ:K_BCB_form}
\end{align}
\end{subequations}%
where $\mathbf{J}_{\mathrm{E},F},\mathbf{K}_{\mathrm{E},F}\in\mathbb{R}^{(4K+2LF)\times(4K+2LF)}$.
At the pseudo-true parameter, $\mathbf{J}_{\mathrm{E},F}$ describes the local curvature of the working log likelihood,
while $\mathbf{K}_{\mathrm{E},F}$ quantifies the score covariance under the true distribution.
They coincide when the working and true distributions match but generally differ under misspecification.

Specifically, the Jacobian separates target and waveform perturbations as $\mathbf{B}_F=[\mathbf{B}_{\theta,F}\ \mathbf{B}_{\xi,F}]\in\mathbb{C}^{2LF\times(4K+2LF)}$, with%
\begin{subequations}%
\label{equ:eve_target_jacobian}%
\begin{align}
\mathbf{B}_{\theta,F}
&=[\mathbf{b}_{1,\alpha_{\mathrm R},F}\ \cdots\ \mathbf{b}_{K,\nu,F}]
\in\mathbb{C}^{2LF\times4K},\\
\mathbf{B}_{\xi,F}
&=[\mathbf{A}_F\ j\mathbf{A}_F]\in\mathbb{C}^{2LF\times2LF},
\end{align}
\end{subequations}%
where $\mathbf{b}_{k,u,F}\triangleq\bigl[\operatorname{vec}(\mathbf{T}_{\mathrm{E},k,u}\mathbf{X}_{\mathrm{TF}})^T,\,\mathbf{0}_{LF}^T\bigr]^T$.
The target columns are ordered target by target, using $u\in\mathcal{A}_{\mathrm{tar}}$ within each target.
The target sensitivity matrices $\mathbf{T}_{\mathrm{E},k,u}\in\mathbb{D}_L$ follow \eqref{equ:bs_derivative_matrices} with the
BS parameters replaced by $\alpha_{\mathrm{E,s},k}$, $\tau_{\mathrm{E,s},k}$,
and $\nu_{\mathrm{E,s},k}$.

\subsection{Nuisance Elimination at Eve}

In joint target--waveform estimation, part of the information in Eve's observations is devoted to estimating the unknown transmitted
signal. The following theorem accounts for reference estimation by eliminating the unknown transmitted waveform as a nuisance
parameter in target parameter estimation.

\begin{theorem}[Effective target matrices]
\label{theorem:eve_effective_matrices}
Suppose that $\widetilde{\mathbf{C}}_{\mathrm{E},F}\succ\mathbf{0}$ and $g_{\mathrm{E,r}}^{\mathrm{L}}\neq0$. For the joint mean Jacobian $\mathbf{B}_F$ and the proper complex Gaussian true distribution in \eqref{equ:p_t_eve}, eliminating the waveform nuisance gives%
\begin{subequations}%
\label{equ:eve_projected_JK}%
\begin{align}
\mathbf{J}_{\theta,F}
&=2\Re\{\mathbf{B}_{\theta,F}^H\mathbf{P}_F\mathbf{B}_{\theta,F}\},
\label{equ:eve_projected_J}\\
\mathbf{K}_{\theta,F}
&=2\Re\{\mathbf{B}_{\theta,F}^H\mathbf{P}_F
\mathbf{C}_{\mathrm{E},F}(\mathbf{X}_{\mathrm{TF}})\mathbf{P}_F\mathbf{B}_{\theta,F}\},
\label{equ:eve_projected_K}
\end{align}
\end{subequations}
where $\mathbf{J}_{\theta,F},\mathbf{K}_{\theta,F}\in\mathbb{R}^{4K\times4K}$, and the nuisance-elimination matrix is
\begin{equation}
\mathbf{P}_F\triangleq\widetilde{\mathbf{C}}_{\mathrm{E},F}^{-1}
-\widetilde{\mathbf{C}}_{\mathrm{E},F}^{-1}\mathbf{A}_F
\bigl(\mathbf{A}_F^H\widetilde{\mathbf{C}}_{\mathrm{E},F}^{-1}\mathbf{A}_F\bigr)^{-1}
\mathbf{A}_F^H\widetilde{\mathbf{C}}_{\mathrm{E},F}^{-1}.
\label{equ:eve_projector}
\end{equation}
When $\mathbf{J}_{\theta,F}$ is nonsingular, the joint target mCRB conditioned on the transmitted signal matrix $\mathbf{X}_{\mathrm{TF}}$ is
\begin{equation}
\mathbf{mCRB}_{\mathrm{E},F}(\mathbf{X}_{\mathrm{TF}})
=\mathbf{J}_{\theta,F}^{-1}\mathbf{K}_{\theta,F}\mathbf{J}_{\theta,F}^{-1}\in\mathbb{R}^{4K\times4K}.
\label{equ:eve_conditional_mcrb}
\end{equation}
\end{theorem}
\begin{proof}
See Appendix~\ref{app:eve_effective_matrices}.
\end{proof}
The nuisance-elimination matrix $\mathbf{P}_F$ removes the component of each target-induced observation change that can be reproduced
by changing the unknown transmitted matrix, retaining only the component that identifies the targets.
Specifically, the elimination matrix has the explicit form
\begin{subequations}%
\label{equ:eve_projector_blocks}%
\begin{align}
\mathbf{P}_F
&=\begin{bmatrix}
\mathbf{I}_F\otimes\mathbf{P}_{\mathrm{ss}}&\mathbf{I}_F\otimes\mathbf{P}_{\mathrm{sr}}\\
\mathbf{I}_F\otimes\mathbf{P}_{\mathrm{rs}}&\mathbf{I}_F\otimes\mathbf{P}_{\mathrm{rr}}
\end{bmatrix},\quad
\mathbf{P}_{\mathrm{rr}}\mathrel{=}\mathbf{Q}_{\mathrm{E}}\mathbf{P}_{\mathrm{ss}},\\
\mathbf{P}_{\mathrm{ss}}&\mathrel{=}\bigl[\sigma^2_{\mathbf{n}_{\mathrm{E},\mathrm{s}}}\mathbf{I}_L+\mathbf{Q}_{\mathrm{E}}\mathbf{\Lambda}\bigr]^{-1},\quad
\mathbf{P}_{\mathrm{sr}}=-\frac{\mathbf{H}_{\mathrm{E,s}}}{g_{\mathrm{E,r}}^{\mathrm{L}}}\mathbf{P}_{\mathrm{ss}},
\end{align}
\end{subequations}%
where $\mathbf{Q}_{\mathrm{E}}\triangleq|g_{\mathrm{E,r}}^{\mathrm{L}}|^{-2}\mathbf{H}_{\mathrm{E,s}}^H\mathbf{H}_{\mathrm{E,s}}\in\mathbb{R}^{L\times L}$,
$\mathbf{P}_{\mathrm{rs}}=\mathbf{P}_{\mathrm{sr}}^H$, and all four blocks lie in $\mathbb{D}_L$.

\subsection{Multiframe mCRB and Moment Approximation at Eve}

In \eqref{equ:eve_projected_JK}, the waveform realization $\mathbf{X}_{\mathrm{TF}}$ affects $\mathbf{J}_{\theta,F}$ and $\mathbf{K}_{\theta,F}$
through $\mathbf{B}_{\theta,F}$ and $\mathbf{C}_{\mathrm{E},F}(\mathbf{X}_{\mathrm{TF}})$.
Owing to their diagonal structure, this dependence reduces to the averages of $|[\mathbf{X}_{\mathrm{TF}}]_{i,f}|^2$ and $|[\mathbf{X}_{\mathrm{TF}}]_{i,f}|^4$
over the $F$ frames in each TF bin $i$, i.e., to the sample second- and fourth-order TF moments.
Replacing them with their expectations under the common power allocation yields realization-independent target matrices.

Stacking $\mathbf{b}_{k,u,F}$ over all target parameters, the Jacobian in \eqref{equ:eve_target_jacobian} has the block form
\begin{equation}
\mathbf{B}_{\theta,F}=\begin{bmatrix}
\mathbf{B}_{\mathrm{s},F}\\\mathbf{0}_{LF\times4K}
\end{bmatrix},\qquad
[\mathbf{B}_{\mathrm{s},F}]_{:,(k,u)}
=\operatorname{vec}(\mathbf{T}_{\mathrm{E},k,u}\mathbf{X}_{\mathrm{TF}}),
\label{equ:eve_surveillance_jacobian}
\end{equation}%
where $\mathbf{B}_{\mathrm{s},F}\in\mathbb{C}^{LF\times4K}$ is the surveillance mean Jacobian and $[\cdot]_{:,(k,u)}$ selects the column for parameter $u$ of target $k$. Substituting this block form and \eqref{equ:eve_projector_blocks} into \eqref{equ:eve_projected_JK} gives the target curvature and target score covariance matrices%
\begin{subequations}%
\label{equ:eve_surveillance_JK}%
\begin{align}
\mathbf{J}_{\theta,F}
&=2\Re\{\mathbf{B}_{\mathrm{s},F}^H
(\mathbf{I}_F\otimes\mathbf{P}_{\mathrm{ss}})\mathbf{B}_{\mathrm{s},F}\},
\label{equ:eve_surveillance_J}\\
\mathbf{K}_{\theta,F}
&=2\Re\{\mathbf{B}_{\mathrm{s},F}^H
[\mathbf{P}_F\mathbf{C}_{\mathrm{E},F}(\mathbf{X}_{\mathrm{TF}})\mathbf{P}_F]_{\mathrm{ss}}
\mathbf{B}_{\mathrm{s},F}\}.
\label{equ:eve_surveillance_K}
\end{align}
\end{subequations}%
A stronger LoS reference, i.e., a larger $|g_{\mathrm{E,r}}^{\mathrm{L}}|$ relative to $\sigma_{\mathbf{n}_{\mathrm{E},\mathrm{r}}}$
and $|g_{\mathrm{E,r}}^{\mathrm{N}}|$, reduces the reference reconstruction term $\mathbf{Q}_{\mathrm{E}}\mathbf{\Lambda}$ in
$\mathbf{P}_{\mathrm{ss}}^{-1}$ entrywise. Hence, $\mathbf{J}_{\theta,F}$ carries more target information,
which tends to lower Eve's mCRB for a given $\mathbf{K}_{\theta,F}$.

For $\mathbf{K}_{\theta,F}$, \eqref{equ:eve_true_cov_frame} and \eqref{equ:eve_projector_blocks} separate the covariance block
in \eqref{equ:eve_surveillance_K} into the surveillance noise, reference noise,
and NLoS contributions as
\begin{equation}
\begin{aligned}
&[\mathbf{P}_F\mathbf{C}_{\mathrm{E},F}(\mathbf{X}_{\mathrm{TF}})\mathbf{P}_F]_{\mathrm{ss}}
=\sigma^2_{\mathbf{n}_{\mathrm{E},\mathrm{s}}}(\mathbf{I}_F\otimes\mathbf{P}_{\mathrm{ss}}^2)\\
&\quad+\sigma^2_{\mathbf{n}_{\mathrm{E},\mathrm{r}}}
(\mathbf{I}_F\otimes\mathbf{P}_{\mathrm{sr}}\mathbf{P}_{\mathrm{rs}})\\
&\quad+|g_{\mathrm{E,r}}^{\mathrm{N}}|^2
(\mathbf{I}_F\otimes\mathbf{P}_{\mathrm{sr}}\mathbf{P}_{\mathrm{rs}})
\operatorname{diag}(|\operatorname{vec}(\mathbf{X}_{\mathrm{TF}})|^2).
\end{aligned}
\label{equ:eve_projected_true_covariance}
\end{equation}%
The first two terms respectively weight surveillance noise through $\mathbf{P}_{\mathrm{ss}}^2$ and transfer reference noise
into the target score covariance matrix through $\mathbf{P}_{\mathrm{sr}}\mathbf{P}_{\mathrm{rs}}$.
The third term adds NLoS reference fluctuations that depend on symbol power.
For fixed working covariance and target sensitivities, each disturbance contributes to the target score covariance $\mathbf{K}_{\theta,F}$
and thus raises Eve's conditional mCRB in~\eqref{equ:eve_conditional_mcrb}.

In the limit of a perfect reference, i.e., $\sigma^2_{\mathbf{n}_{\mathrm{E},\mathrm{r}}},|g_{\mathrm{E,r}}^{\mathrm{N}}|^2\to0$
with $g_{\mathrm{E,r}}^{\mathrm{L}}\neq0$, the transmitted signal becomes known to Eve and the reference noise and NLoS contributions
in \eqref{equ:eve_projected_true_covariance} vanish. Consequently,
\begin{equation*}
\mathbf{P}_{\mathrm{ss}}\to\sigma^{-2}_{\mathbf{n}_{\mathrm{E},\mathrm{s}}}\mathbf{I}_L,\quad
[\mathbf{P}_F\mathbf{C}_{\mathrm{E},F}(\mathbf{X}_{\mathrm{TF}})\mathbf{P}_F]_{\mathrm{ss}}
\to\sigma^{-2}_{\mathbf{n}_{\mathrm{E},\mathrm{s}}}\mathbf{I}_{LF}.
\end{equation*}
Thus, $\mathbf{K}_{\theta,F}\to\mathbf{J}_{\theta,F}$, recovering the known-waveform CRB for a nonsingular limiting target curvature matrix.

For the target curvature matrix $\mathbf{J}_{\theta,F}$, the waveform realization enters only through its sample second-order TF moments. We substitute \eqref{equ:eve_target_jacobian} into \eqref{equ:eve_surveillance_J} to obtain%
\begin{subequations}%
\label{equ:eve_J_av_cf}%
\begin{align}
[\mathbf{J}_{\theta,F}]_{(k,u),(\ell,v)}
&=2\Re\{\mathbf{b}_{k,u,F}^H\mathbf{P}_F\mathbf{b}_{\ell,v,F}\}
\label{equ:eve_J_av_jacobian}\\
&=2\Re\!\left\{\operatorname{Tr}\!\left(
\mathbf{P}_{\mathrm{ss}}\mathbf{T}_{\mathrm{E},\ell,v}
\mathbf{X}_{\mathrm{TF}}\mathbf{X}_{\mathrm{TF}}^H\mathbf{T}_{\mathrm{E},k,u}^H\right)\right\}.
\label{equ:eve_J_av_trace}
\end{align}
\end{subequations}%
Replacing the average $\mathbf{X}_{\mathrm{TF}}\mathbf{X}_{\mathrm{TF}}^H/F$ in \eqref{equ:eve_J_av_trace} with its expectation $\mathbf{R}_x$, we define
\begin{equation}
[\widetilde{\mathbf{J}}_{\theta,F}]_{(k,u),(\ell,v)}
\triangleq2F\Re\!\left\{\operatorname{Tr}\!\left(
\mathbf{P}_{\mathrm{ss}}\mathbf{T}_{\mathrm{E},\ell,v}\mathbf{R}_x\mathbf{T}_{\mathrm{E},k,u}^H\right)\right\},
\label{equ:eve_J_av_moment}
\end{equation}%
where $\widetilde{\mathbf{J}}_{\theta,F}\in\mathbb{R}^{4K\times4K}$ statistically approximates the target curvature matrix, i.e., $\mathbf{J}_{\theta,F}\approx\widetilde{\mathbf{J}}_{\theta,F}$.

For the target score covariance matrix $\mathbf{K}_{\theta,F}$, the NLoS contribution depends on the sample fourth-order TF moments.
Substituting \eqref{equ:eve_surveillance_jacobian} and \eqref{equ:eve_projected_true_covariance} into \eqref{equ:eve_surveillance_K}
and replacing $\mathbf{X}_{\mathrm{TF}}\mathbf{X}_{\mathrm{TF}}^H/F$ by $\mathbf{R}_x$ and the sample fourth-order moment in
each TF bin $i$ by $[\mathbf{Q}_x^{(4)}]_{i,i}$ gives
\begin{equation}
\begin{aligned}
[\widetilde{\mathbf{K}}_{\theta,F}]_{(k,u),(\ell,v)}
&\triangleq2F\Re\!\Bigl\{
\sigma^2_{\mathbf{n}_{\mathrm{E},\mathrm{s}}}
\operatorname{Tr}\!\left(\mathbf{P}_{\mathrm{ss}}^2\mathbf{T}_{\mathrm{E},\ell,v}\mathbf{R}_x\mathbf{T}_{\mathrm{E},k,u}^H\right)\\
&\quad+\sigma^2_{\mathbf{n}_{\mathrm{E},\mathrm{r}}}
\operatorname{Tr}\!\left(\mathbf{P}_{\mathrm{sr}}\mathbf{P}_{\mathrm{rs}}
\mathbf{T}_{\mathrm{E},\ell,v}\mathbf{R}_x\mathbf{T}_{\mathrm{E},k,u}^H\right)\\
&\quad+|g_{\mathrm{E,r}}^{\mathrm{N}}|^2
\operatorname{Tr}\!\left(\mathbf{P}_{\mathrm{sr}}\mathbf{P}_{\mathrm{rs}}
\mathbf{T}_{\mathrm{E},\ell,v}\mathbf{Q}_x^{(4)}\mathbf{T}_{\mathrm{E},k,u}^H\right)\Bigr\},
\end{aligned}
\label{equ:eve_K_av_cf}
\end{equation}%
where $\mathbf{K}_{\theta,F}\approx\widetilde{\mathbf{K}}_{\theta,F}\in\mathbb{R}^{4K\times4K}$,
and $\mathbf{Q}_x^{(4)}\in\mathbb{R}^{L\times L}$ is diagonal with entries $[\mathbf{Q}_x^{(4)}]_{i,i}=[\mathbf{q}_x^{(4)}]_i\triangleq\mathbb{E}\{|[\mathbf{X}_{\mathrm{TF}}]_{i,f}|^4\}$,
$i=1,\ldots,L$. These moments are independent of $f$ under the common power allocation.
Substituting these approximations into \eqref{equ:eve_conditional_mcrb} gives
\begin{equation}
\mathbf{mCRB}_{\mathrm{E},F}(\mathbf{X}_{\mathrm{TF}})
\approx\widetilde{\mathbf{J}}_{\theta,F}^{-1}
\widetilde{\mathbf{K}}_{\theta,F}\widetilde{\mathbf{J}}_{\theta,F}^{-1},
\label{equ:eve_mcrb_def}
\end{equation}%
which is denoted by $\mathbf{mCRB}_{\mathrm{E}}(\mathbf{p}_{\mathrm{D}})$ and applied in the following optimization.

\subsection{Relation Between Data-Domain Power and Eve's mCRB}
To make the dependence of Eve's mCRB on the data-domain power allocation explicit,
we examine how the moments in \eqref{equ:eve_J_av_moment} and \eqref{equ:eve_K_av_cf} enter \eqref{equ:eve_mcrb_def}.
The matrix $\mathbf{R}_x$ enters both $\widetilde{\mathbf{J}}_{\theta,F}$ and $\widetilde{\mathbf{K}}_{\theta,F}$,
whereas $\mathbf{Q}_x^{(4)}$ enters only $\widetilde{\mathbf{K}}_{\theta,F}$.

Specifically, recall that $\mathbf{R}_x=\mathbf{U}\operatorname{diag}(\mathbf{p}_{\mathrm{D}})\mathbf{U}^{H}$,
where $\mathbf{p}_{\mathrm{D}}=[p_{\mathrm{D},1},\ldots,p_{\mathrm{D},L}]^T$.
The diagonal trace weights in \eqref{equ:eve_J_av_moment} and \eqref{equ:eve_K_av_cf} make their second-order terms depend only
on $\mathbf{q}_{x}^{(2)}$, where
\begin{align}
    q_{x,i}^{(2)}
    \triangleq
    \big[\mathbf{q}_{x}^{(2)}\big]_i
    =
    \sum\nolimits_{\ell=1}^{L}|U_{i,\ell}|^2 p_{\mathrm{D},\ell},
    \qquad i=1,\ldots,L.
    \label{equ:qx2_from_power}
\end{align}

Moreover, for i.i.d.\ zero-mean proper symbols, the entries of $\mathbf{Q}_x^{(4)}$ depend on $\mathbf{p}_{\mathrm{D}}$ through
\begin{equation}
[\mathbf{q}_x^{(4)}]_i
=2\big(q_{x,i}^{(2)}\big)^2
+(q_s^{(4)}-2)\sum\nolimits_{\ell=1}^{L}|U_{i,\ell}|^4p_{\mathrm{D},\ell}^{2},
\label{equ:qx4_closed_form_entry}
\end{equation}%
where $q_s^{(4)}\triangleq\mathbb{E}\{|[\mathbf{S}]_{\ell,f}|^4\}$ is the fourth-order moment of one data symbol with unit power, $q_{x,i}^{(2)}=[\mathbf{R}_x]_{i,i}$, and $i=1,\ldots,L$.

\begin{figure}[!t]
    \centering
    \includegraphics[width=\columnwidth]{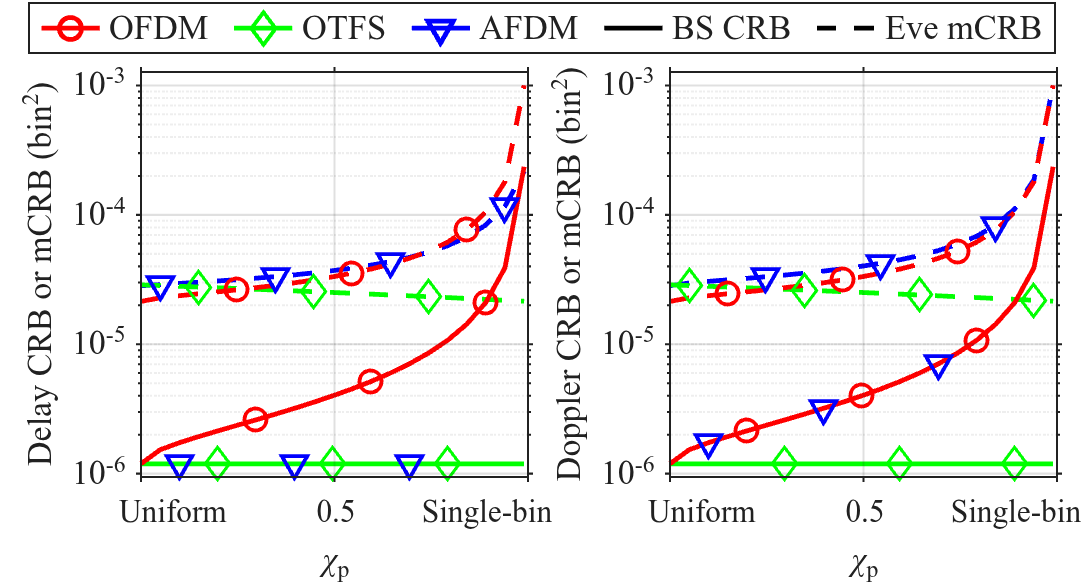}%
    \caption{Single-target BS CRBs (solid) and Eve's mCRBs (dashed) for delay (left) and Doppler (right) versus the power concentration index $\chi_{\mathrm{p}}$ in the symmetric case of Remark~\ref{rem:dd_asymmetry}. Here $M=N=16$, $\kappa_{\mathrm{e}}=0$~dB, and the sensing SNR and the reference channel LoS SNR are $10$ and $5$~dB, respectively. The BS, Eve, and target are at $(0,0)$, $(30,30)$, and $(19.5,10.5)$~m, respectively. The quadrature amplitude modulation (QAM) order, carrier frequency, $\Delta f$, and $F$ follow~Table~\ref{tab:design_exp12_params}. The CP and AFDM settings follow Section~\ref{sec:sim}.}
    \label{fig:exp12_combined}
\end{figure}

Consequently, mapped through the waveform modulation matrix $\mathbf{U}$, the data-domain power allocation $\mathbf{p}_{\mathrm{D}}$
shapes Eve's mCRB through $\mathbf{R}_x$ and, jointly with $q_s^{(4)}$, $\mathbf{Q}_x^{(4)}$,
whereas the BS CRB in \eqref{equ:bs_CRB_all_def} involves only $\mathbf{R}_x$.
As $\mathbf{U}$ differs across waveforms, the same $\mathbf{p}_{\mathrm{D}}$ affects the TF domain differently.
Fig.~\ref{fig:exp12_combined} illustrates this waveform dependence at fixed total power.
For $\mathbf{p}_{\mathrm{D}}$ satisfying \eqref{equ:power_budget}, we use the power concentration index $\chi_{\mathrm{p}}(\mathbf{p}_{\mathrm{D}})\triangleq\bigl(L\sum\nolimits_{i=1}^{L}p_{\mathrm{D},i}^2/P_{\mathrm{tx}}^2-1\bigr)/(L-1)\in[0,1]$,
which is zero for uniform allocation and one for single-bin concentration.
For delay, only OFDM narrows the frequency aperture and raises its BS CRB.
The concentrated bin power also strengthens the NLoS reference disturbance and limits Eve's reference-channel SINR,
raising the delay mCRBs of OFDM and AFDM, whereas that of OTFS decreases slightly.
For Doppler, the narrower time aperture of OFDM and AFDM raises their BS CRBs and further raises their Doppler mCRBs,
whereas the CRB of OTFS remains unchanged and its mCRB decreases slightly.

\section{ROI Characterization, Protected Sector Determination, and Power Allocation}
\label{sec:roi_sig_opt}

{In this section, we model the distinct ROIs of Eve and the BS in the sensing scenario for passive sensing and sensing privacy design, respectively.\footnote{Section~\ref{sec:sim} specifies the nominal noise variances in Assumption~A.1. Lower or higher nominal values yield more conservative or relaxed estimates of Eve's ROI, respectively. The difference from actual values is distinct from Eve's model misspecification and is not captured by the mCRB.} } Based on these ROIs, we define a protected sector and formulate the proposed power allocation problem for ISAC sensing privacy.

\subsection{ROI Characterization and Protected Sector}

\begin{figure}[!tb]
    \centering
    \includegraphics[width=2.394in]{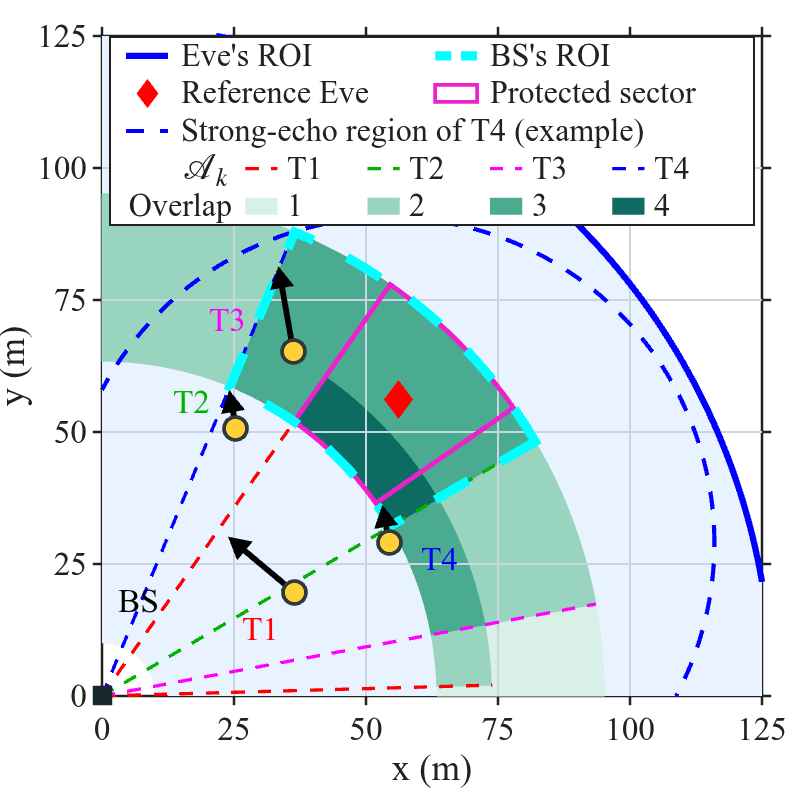}%
    \caption{Simulated sensing scenario. Blue and cyan outline Eve's ROI and the BS's ROI, respectively, and the protected sector (magenta) lies in their overlap. As an example, the strong-echo region of T4 lies inside the dashed circle, along which the path gains at Eve and the BS are equal.}
    \label{fig:scene}
\end{figure}

The BS combines the target ranges and angles from the first stage of the sensing privacy framework with geometry-dependent path
loss to predict the received reference and surveillance powers at candidate Eve locations.
Comparing these powers with the reference-channel SINR and surveillance-channel SNR thresholds under the nominal noise levels
in Assumption~A.1, the BS determines Eve's physical sensing ROI. To prioritize sensing privacy,
the BS also determines its own ROI from the locations where target echoes are at least as strong at Eve as at the BS.
The protected sector for sensing privacy design is finally determined within the overlap of the two ROIs,
as shown in Fig.~\ref{fig:scene}.

\subsubsection{Eve's ROI}

Taking the BS as the origin, let $\mathcal{R}_{\mathrm{T}}\triangleq\{\mathbf{r}_{\mathrm{T},k}\}_{k=1}^{K}$ denote the target
locations estimated by the BS through preliminary sensing and tracking in the first stage of the proposed framework,
which remain fixed during optimization. For a candidate Eve location $\mathbf{r}_{\mathrm{E}}\in\mathbb{R}^{2}$,
the BS--Eve, BS--target, and target--Eve distances are $d_{\mathrm{E}}\triangleq\|\mathbf{r}_{\mathrm{E}}\|$,
$d_{\mathrm{T},k}\triangleq\|\mathbf{r}_{\mathrm{T},k}\|$, and $d_{\mathrm{TE},k}\triangleq\|\mathbf{r}_{\mathrm{E}}-\mathbf{r}_{\mathrm{T},k}\|$,
respectively. Based on these distances, Eve's physical sensing ROI in the open planar scenario is determined by path loss and
the surveillance and reference thresholds.

The surveillance-channel SNR at Eve compares the received surveillance signal power of each target with the noise power.
For target $k$, the surveillance channel gain is $|\alpha_{\mathrm{E,s},k}|^2=\beta_0\sigma_{\mathrm{RCS}}/(d_{\mathrm{T},k}^2d_{\mathrm{TE},k}^2)$,
where $\beta_0$ is the path loss coefficient at unit distance and $\sigma_{\mathrm{RCS}}$ is the target RCS.
Since $P_{\mathrm{tx}}$ in \eqref{equ:power_budget} is defined over one frame,
the noise powers of Eve's surveillance and reference channels are likewise defined over one frame as $P_{\mathrm{n},b}\triangleq\mathbb{E}\{\|\mathbf{n}_{\mathrm{E},b}^{(f)}\|_2^2\}=L\sigma^2_{\mathbf{n}_{\mathrm{E},b}}$,
$b\in\{\mathrm{s},\mathrm{r}\}$, where $\mathbf{n}_{\mathrm{E},b}^{(f)}$ is the $f$th column of $\mathbf{N}_{\mathrm{E},b}$.
Their ratio gives the surveillance-channel SNR over one frame,
\begin{equation}
\mathrm{SNR}_{\mathrm{s},k}(\mathbf{r}_{\mathrm{E}})
=\frac{P_{\mathrm{tx}}\beta_0\sigma_{\mathrm{RCS}}}
{P_{\mathrm{n},\mathrm{s}}d_{\mathrm{T},k}^2d_{\mathrm{TE},k}^2}
=\frac{C_{\mathrm{s}}}{d_{\mathrm{T},k}^2d_{\mathrm{TE},k}^2},
\label{equ:roi_snr_s}
\end{equation}%
where $C_{\mathrm s}\triangleq P_{\mathrm{tx}}\beta_0\sigma_{\mathrm{RCS}}/P_{\mathrm{n},\mathrm s}$.
Since coherent detection over the $LF$ TF samples of all $F$ frames yields an integration gain of $LF$,
Eve detects target $k$ when $LF\,\mathrm{SNR}_{\mathrm s,k}\ge\Gamma_{\mathrm s}$.
This condition defines the circle $\mathcal{R}_{\mathrm{s},k}\triangleq\{\mathbf{r}_{\mathrm{E}}:d_{\mathrm{TE},k}\le R_{\mathrm{s},k}\}$
centered at target $k$, where $R_{\mathrm{s},k}\triangleq c_{\mathrm{s}}/d_{\mathrm{T},k}$ and $c_{\mathrm s}\triangleq\sqrt{LFC_{\mathrm s}/\Gamma_{\mathrm s}}$.

Eve's reference channel has gain $|\alpha_{\mathrm{E,r}}|^2=\beta_0/d_{\mathrm{E}}^2$,
and the NLoS component acts as interference. The corresponding power ratio over one frame gives the reference-channel SINR
{
\begin{equation}
\mathrm{SINR}_{\mathrm{r}}(d_{\mathrm{E}})
=
\frac{P_{\mathrm{tx}}\beta_0\kappa_{\mathrm{e}}}
{P_{\mathrm{tx}}\beta_0+(\kappa_{\mathrm{e}}+1)P_{\mathrm{n},\mathrm{r}}d_{\mathrm{E}}^2}.
\label{equ:roi_sinr_d}
\end{equation}%
}%
Reconstructing the reference signal sample by sample requires $\mathrm{SINR}_{\mathrm r}(d_{\mathrm E})\ge\Gamma_{\mathrm r}$
with $0<\Gamma_{\mathrm r}<\kappa_{\mathrm e}$. This condition defines the circle $\mathcal{R}_{\mathrm{r}}\triangleq\{\mathbf{r}_{\mathrm{E}}:d_{\mathrm{E}}\le R_{\mathrm{r}}\}$
centered at the BS, where $R_{\mathrm{r}}\triangleq\sqrt{P_{\mathrm{tx}}\beta_0(\kappa_{\mathrm{e}}-\Gamma_{\mathrm{r}})/(\Gamma_{\mathrm{r}}(\kappa_{\mathrm{e}}+1)P_{\mathrm{n},\mathrm{r}})}$.

Eve's ROI comprises locations with a usable reference and a detectable received surveillance signal from at least one BS-detected target,
\begin{equation}
\mathcal{R}_{\mathrm{E\text{-}ROI}}
\triangleq\mathcal{R}_{\mathrm{r}}\cap
\left(\bigcup\nolimits_{k=1}^{K}\mathcal{R}_{\mathrm{s},k}\right).
\label{equ:roi_total_region}
\end{equation}%
To avoid singular path loss, all distances are at least a common minimum distance $d_{\min}>0$.
Hence, all regions are restricted to locations satisfying $d_{\mathrm{E}}\ge d_{\min}$ and $d_{\mathrm{TE},k}\ge d_{\min}$ for
all $k$.

\subsubsection{BS's ROI}

The BS could define its ROI to prioritize sensing privacy design at Eve locations with strong target echoes,
i.e., echoes whose path gain at Eve is no smaller than at the BS. Radially,
the BS can construct its ROI within a BS--Eve interval $[R_{\mathrm{in}},R_{\mathrm{out}}]$.
The outer radius $R_{\mathrm{out}}\le R_{\mathrm r}$ sets the minimum reference-channel SINR considered in the design,
whereas the inner radius $R_{\mathrm{in}}$ accounts for the practical feasibility of separating direct and reflected paths in
Assumption~A.5. To determine the angular extent, let $\phi_{\mathrm T,k}$ and $\phi_{\mathrm E}$ denote the azimuth angles of
target $k$ and Eve as viewed from the BS.
The following proposition gives a construction of the BS's ROI from this angular extent, as shown in Fig.~\ref{fig:scene}.
\begin{proposition}[BS's ROI based on common strong-echo azimuth angles]
\label{proposition:strong_echo_sector}
Let $\mathcal K_{\mathrm{SE}}$ be a nonempty target subset selected by the BS.
Suppose that a common strong-echo azimuth angle exists, at which the echoes of all targets in $\mathcal K_{\mathrm{SE}}$ are
strong at every radius in the interval. Then the set of Eve's common strong-echo azimuth angles is $\mathcal A_{\mathrm{SE}}=\bigcap\nolimits_{k\in\mathcal K_{\mathrm{SE}}}\mathcal A_k$,
where
\begin{equation}
\label{equ:strong_echo_angles}
\mathcal A_k\triangleq\left\{\phi:\left|\angle e^{j(\phi-\phi_{\mathrm T,k})}\right|\le\arccos\!\left(\frac{R_{\mathrm{out}}}{2d_{\mathrm T,k}}\right)\right\},
\end{equation}
and the BS's ROI is
\[
\mathcal R_{\mathrm{BS\text{-}ROI}}\triangleq
\bigl\{\mathbf r_{\mathrm E}:R_{\mathrm{in}}\le d_{\mathrm E}\le R_{\mathrm{out}},
\,\phi_{\mathrm E}\in\mathcal A_{\mathrm{SE}}
\bigr\}.
\]
\end{proposition}
\begin{proof}
Since the echoes received at Eve and at the BS follow the same path-loss model and share the BS--target distance $d_{\mathrm T,k}$,
the echo of target $k$ is strong exactly when $d_{\mathrm{TE},k}\le d_{\mathrm T,k}$.
For Eve at azimuth angle $\phi$ and $d_{\mathrm E}>0$, the cosine rule turns this condition into $d_{\mathrm E}\le 2d_{\mathrm T,k}\cos(\phi-\phi_{\mathrm T,k})$.
Since the right-hand side does not depend on $d_{\mathrm E}$, the condition holds throughout the interval exactly when $R_{\mathrm{out}}\le 2d_{\mathrm T,k}\cos(\phi-\phi_{\mathrm T,k})$.
The assumed common angle ensures that this inequality is solvable for each $k\in\mathcal K_{\mathrm{SE}}$,
which requires $R_{\mathrm{out}}\le 2d_{\mathrm T,k}$. Solving the inequality for $\phi$ yields \eqref{equ:strong_echo_angles},
and combining the intersection $\mathcal A_{\mathrm{SE}}$ with the radial interval yields the BS's ROI.
\end{proof}

If the selected targets share no strong-echo azimuth angle over the radial interval,
the BS can reduce the outer radius $R_{\mathrm{out}}$, which widens each $\mathcal A_k$,
or adopt alternative ROI construction methods. Efficient construction methods for the BS's ROI are a valuable direction for future
work.

\par

\subsubsection{Protected Sector for Power Allocation}

The protected sector is determined within the intersection of the BS's and Eve's ROIs,
subject to the minimum link distances. For a central azimuth angle $\phi_0$ and width $\Delta\phi$,
it is defined as
\begin{equation}
\label{equ:protected_sector}
\mathcal R_{\mathrm{sec}}\triangleq
\left\{\mathbf r_{\mathrm E}\in\mathcal R_{\mathrm{ROI}}:
\left|\angle e^{j(\phi_{\mathrm E}-\phi_0)}\right|\le\Delta\phi/2\right\},
\end{equation}
where $\mathcal R_{\mathrm{ROI}}\triangleq\mathcal R_{\mathrm{BS\text{-}ROI}}\cap\mathcal R_{\mathrm{E\text{-}ROI}}$.
In Fig.~\ref{fig:scene}, Eve's ROI contains the locations that satisfy the reference condition and the surveillance condition
of at least one target. The BS's ROI follows from Proposition~\ref{proposition:strong_echo_sector} with targets T2--T4,
i.e., $\mathcal K_{\mathrm{SE}}=\{2,3,4\}$, since T1 does not provide strong echoes throughout the radial interval.
The $20^\circ$ protected sector lies within the overlap of the two ROIs and also covers part of T1's strong-echo region at shorter
distances.
\par

\subsection{Sensing Privacy Metrics Within the Protected Sector}

Since Eve's location in the protected sector is unknown, we sample $Q$ Eve locations in $\mathcal R_{\mathrm{sec}}$ and pair
each location with the fixed BS target set $\mathcal R_{\mathrm T}$, indexed by $\mathcal K_{\mathrm{BS}}(\mathcal R_{\mathrm T})\triangleq\{1,\ldots,K\}$,
to form $\widehat{\mathcal Z}\triangleq\{(\mathbf r_{\mathrm E}^{(q)},\mathcal R_{\mathrm T})\}_{q=1}^{Q}$.
At each geometry $\boldsymbol{\zeta}\in\widehat{\mathcal Z}$, the BS joint CRB uses all $K$ targets,
while Eve's joint mCRB uses only Eve's detectable targets $\mathcal K_{\mathrm E}(\boldsymbol{\zeta})\triangleq\{k\in\{1,\ldots,K\}:d_{\mathrm{TE},k}\le R_{\mathrm{s},k}\}$,
with $K_{\mathrm E}(\boldsymbol{\zeta})\triangleq|\mathcal K_{\mathrm E}(\boldsymbol{\zeta})|\ge1$ by construction.

At each sampled Eve location, we define the ratio of Eve's mCRB to the BS's CRB,
expressed in dB, as the privacy ratio for detectable target $k$ and parameter $a\in\mathcal{A}_{\mathrm{sen}}\triangleq\{\tau,\nu\}$,
{
\setlength{\abovedisplayskip}{5pt plus 2pt minus 1pt}\setlength{\belowdisplayskip}{4pt plus 2pt minus 1pt}%
\setlength{\abovedisplayshortskip}{2pt plus 2pt}\setlength{\belowdisplayshortskip}{4pt plus 2pt minus 1pt}%
\begin{equation}
S_{k,a}^{\mathrm{dB}}(\mathbf{p}_{\mathrm{D}};\boldsymbol{\zeta})
\triangleq 10\log_{10}\!\frac{\left[\mathbf{mCRB}_{\mathrm{E},k}(\mathbf{p}_{\mathrm{D}};\boldsymbol{\zeta})\right]_{i_a,i_a}}
{\left[\mathbf{CRB}_{\mathrm{BS},k}(\mathbf{p}_{\mathrm{D}};\mathcal{R}_{\mathrm{T}})\right]_{i_a,i_a}},
\label{equ:defense_security_ratio}
\end{equation}%
}%
where $i_{\tau}=3$, $i_{\nu}=4$, and the $4\times4$ target blocks $\mathbf{mCRB}_{\mathrm{E},k}$ and $\mathbf{CRB}_{\mathrm{BS},k}$
are extracted from the joint bounds in \eqref{equ:eve_mcrb_def} and \eqref{equ:bs_CRB_all_def}.
Averaging these ratios over Eve's detectable targets and both parameters defines the average privacy ratio,
{
\setlength{\abovedisplayskip}{5pt plus 2pt minus 1pt}\setlength{\belowdisplayskip}{4pt plus 2pt minus 1pt}%
\setlength{\abovedisplayshortskip}{2pt plus 2pt}\setlength{\belowdisplayshortskip}{4pt plus 2pt minus 1pt}%
\begin{equation}
S_{\mathrm{E}}^{\mathrm{av}}(\mathbf{p}_{\mathrm{D}};\boldsymbol{\zeta})
\triangleq
\frac{1}{2K_{\mathrm{E}}(\boldsymbol{\zeta})}
\sum_{k\in\mathcal{K}_{\mathrm{E}}(\boldsymbol{\zeta})}
\sum_{a\in\mathcal{A}_{\mathrm{sen}}}
S_{k,a}^{\mathrm{dB}}(\mathbf{p}_{\mathrm{D}};\boldsymbol{\zeta}).
\label{equ:defense_eve_metric_geom}
\end{equation}%
}%

\par
To ensure the BS's sensing accuracy, we average the delay and Doppler CRBs of each target and take the largest average,
{
\setlength{\abovedisplayskip}{5pt plus 2pt minus 1pt}\setlength{\belowdisplayskip}{4pt plus 2pt minus 1pt}%
\setlength{\abovedisplayshortskip}{2pt plus 2pt}\setlength{\belowdisplayshortskip}{4pt plus 2pt minus 1pt}%
\begin{equation}
J_{\mathrm{BS}}(\mathbf{p}_{\mathrm{D}};\mathcal{R}_{\mathrm{T}})\!\triangleq\!
\max_{k\in\mathcal{K}_{\mathrm{BS}}(\mathcal{R}_{\mathrm{T}})}\!\tfrac{1}{2}\!\sum_{a\in\mathcal{A}_{\mathrm{sen}}}\!
\bigl[\mathbf{CRB}_{\mathrm{BS},k}(\mathbf{p}_{\mathrm{D}};\mathcal{R}_{\mathrm{T}})\bigr]_{i_a,i_a},
\label{equ:defense_bs_metric_geom}
\end{equation}
}%
which serves as the BS sensing constraint in the following optimization.
\subsection{Power Allocation Optimization for Sensing Privacy}

With $\mathbf U$ and the symbol distribution fixed, we optimize $\mathbf p_{\mathrm D}$ over $\mathcal P\triangleq\{\mathbf p_{\mathrm D}\in\mathbb R_{+}^{L\times1}\mid\mathbf 1_L^T\mathbf p_{\mathrm D}=P_{\mathrm{tx}}\}$ to maximize the smallest average privacy ratio over sampled Eve geometries, i.e., the worst-case privacy ratio, subject to the BS sensing and UE communication rate constraints with thresholds $\Gamma_{\mathrm{BS}}>0$ and $\Gamma_{\mathrm c}\ge0$ on \eqref{equ:defense_bs_metric_geom} and \eqref{equ:comm_rate_power}, respectively,%
{%
\setlength{\abovedisplayskip}{5pt plus 2pt minus 1pt}\setlength{\belowdisplayskip}{4pt plus 2pt minus 1pt}%
\setlength{\abovedisplayshortskip}{2pt plus 2pt}\setlength{\belowdisplayshortskip}{4pt plus 2pt minus 1pt}%
\begin{subequations}%
\label{equ:defense_wc_problem_cont}%
\begin{align}
\max_{\mathbf{p}_{\mathrm{D}}\in\mathcal{P}}\quad
&\min_{\boldsymbol{\zeta}\in\widehat{\mathcal{Z}}}
S_{\mathrm{E}}^{\mathrm{av}}(\mathbf{p}_{\mathrm{D}};\boldsymbol{\zeta})\\
\text{s.t.}\quad
&J_{\mathrm{BS}}(\mathbf{p}_{\mathrm{D}};\mathcal{R}_{\mathrm{T}})\le \Gamma_{\mathrm{BS}},\\
&R_{\mathrm{c}}(\mathbf{p}_{\mathrm{D}})\ge \Gamma_{\mathrm{c}}.
\end{align}
\end{subequations}%
}%
Since the mCRB depends on $\mathbf p_{\mathrm D}$ through matrix inverses and the worst-case Eve geometry switches as $\mathbf p_{\mathrm D}$
changes, problem \eqref{equ:defense_wc_problem_cont} is nonconvex and nonsmooth.
We therefore solve \eqref{equ:defense_wc_problem_cont} using simulated annealing with sufficient iterations.

\section{Numerical Results}
\label{sec:sim}

In this section, we assess the optimized data-domain power allocations in terms of sensing privacy and accuracy,
protection coverage, communication performance, and design tradeoffs.\footnote{For regional bounds,
we retain the largest detectable target subset whose DD separation satisfies the requirement for reliable CRB evaluation \cite{stoica_music_1989,xia_joint_2026}.
Echoes from the excluded targets are assumed to be ideally canceled at Eve.} Table~\ref{tab:design_exp12_params} lists the common
simulation parameters, in which the design SNRs set the nominal noise variances in Assumption~A.1.
For simplicity, we restrict the targets and evaluated Eve locations to the first quadrant within the delay-unambiguous radius
$R_{\mathrm u}=0.98c/((1+\sqrt{2})\Delta f)$, with $c$ the speed of light and $(1+\sqrt{2})R_{\mathrm u}$ the longest bistatic
path. To evaluate Eve's sensing performance at a single location in the protected sector,
we place the reference Eve at the center of the protected sector, as shown in Fig.~\ref{fig:scene}.
The UE channel follows from the UE location and velocity.

\begin{table}[!t]
    \caption{Common Simulation Parameters}
    \label{tab:design_exp12_params}
    \centering
    \footnotesize
    \begin{tabular}{@{}p{0.44\columnwidth}p{0.48\columnwidth}@{}}
        \toprule
        {\bfseries Parameter} & {\bfseries Value} \\
        \midrule
        Data symbol modulation & 64-QAM \\
        Carrier freq., subcarrier spacing & $70$ GHz, $960$ kHz \\
        Time slots, frames & $N=32$, $F=50$ \\
        CP length, symbol interval & $5T/8$, $1.693~\mu\mathrm{s}$ \\
        Scenario radius & $R_{\mathrm u}=126.85$ m \\
        Path coef., min. link distance & $\beta_0=80$ m$^2$, $d_{\min}=1$ m \\
        Physical target count, RCS & $K=4$, $\sigma_{\mathrm{RCS}}=10$ m$^2$ \\
        Rician factors (UE,\newline Ref. channel of Eve) & $8$ dB, $35$ dB \\
        BS total transmit power & $P_{\mathrm{tx}}=100$ W \\
        Design SNR (BS, Eve, UE) & $-10$, $-10$, $10$ dB \\
        Ref. channel LoS SNR of Eve & $25$ dB \\
        UE location, velocity & $(60,10)$ m, $(3,0)$ m/s \\
        Target locations (m), T1--T4 & $(36.4,19.6)$, $(25.4,50.7)$,\newline $(36.2,65.2)$, $(54.4,29.0)$ \\
        Target speeds (m/s), T1--T4 & $18$, $8$, $18$, $8$ \\
        Target headings, T1--T4 & $140^{\circ}$, $100^{\circ}$, $100^{\circ}$, $100^{\circ}$ \\
        Reference Eve (angle, radius) & $45^{\circ}$, $0.625R_{\mathrm u}$ \\
        Eve's ROI detection thresholds & $\Gamma_{\mathrm{r}}=10$ dB, $\Gamma_{\mathrm s}=13$ dB \\
        BS's ROI radial interval & $[0.50,0.75]R_{\mathrm u}$ \\
        Protected sector (center, width) & $45^{\circ}$, $20^{\circ}$ \\
        \bottomrule
    \end{tabular}
\end{table}

\begin{figure}[!t]
    \centering
    \includegraphics[width=0.800\columnwidth]{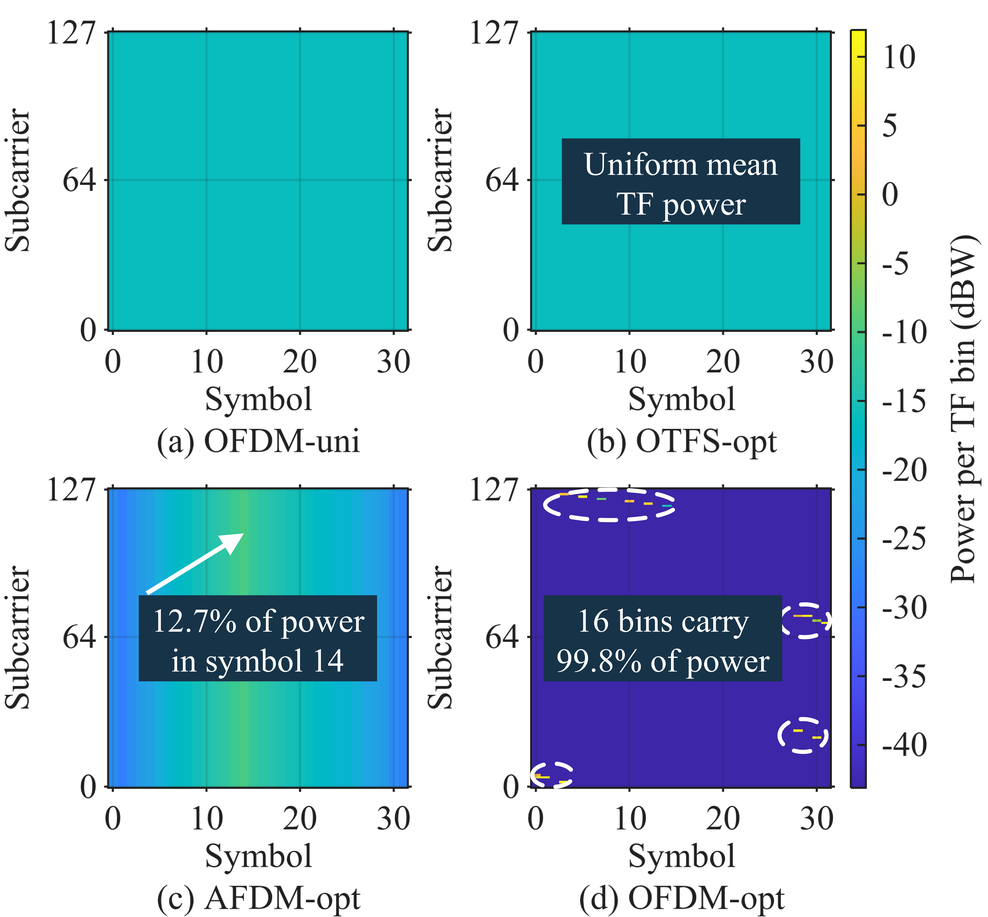}%
    \caption{TF power distributions under uniform (uni) and optimized (opt) data-domain power allocations.}
\label{fig:exp3_power}
\end{figure}

\begin{figure*}[!t]
    \centering
    \includegraphics[width=\textwidth]{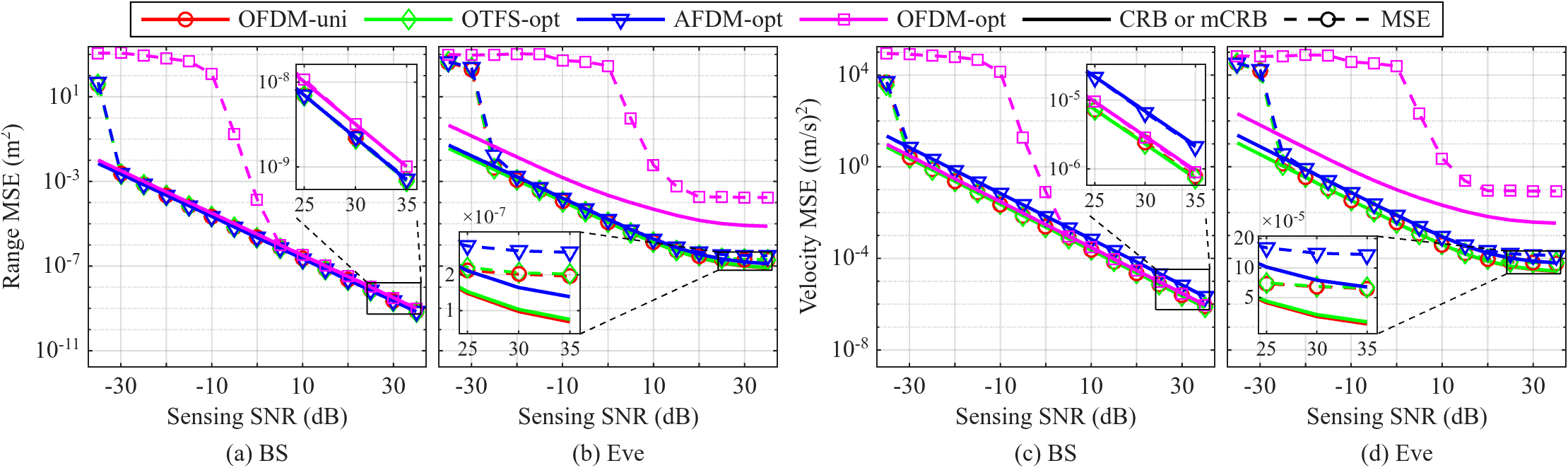}%
    \caption{Range and velocity bounds and MSEs averaged over four targets at the BS in (a) and (c) and at the reference Eve in (b) and (d), with $M=128$, $\Gamma_{\mathrm{BS}}=6.229\times10^{-5}\,\mathrm{bin}^2$, and $\Gamma_{\mathrm c}=0$. The sensing SNR of receiver $b\in\{\mathrm{BS},\mathrm E\}$, $\rho_b=P_{\mathrm{tx}}\sum\nolimits_{k=1}^{K}|\alpha_{b,\mathrm s,k}|^2/(KL\sigma^2_{\mathbf n_{b,\mathrm s}})$, is swept via $\sigma^2_{\mathbf n_{b,\mathrm s}}$ with $\rho_{\mathrm{BS}}=\rho_{\mathrm E}$. Each allocation uses the same $F=50$ frames across $512$--$8192$ trials per SNR point.}
    \label{fig:exp3_snr}
\end{figure*}

\begin{figure*}[!t]
    \centering
    \includegraphics[width=\textwidth]{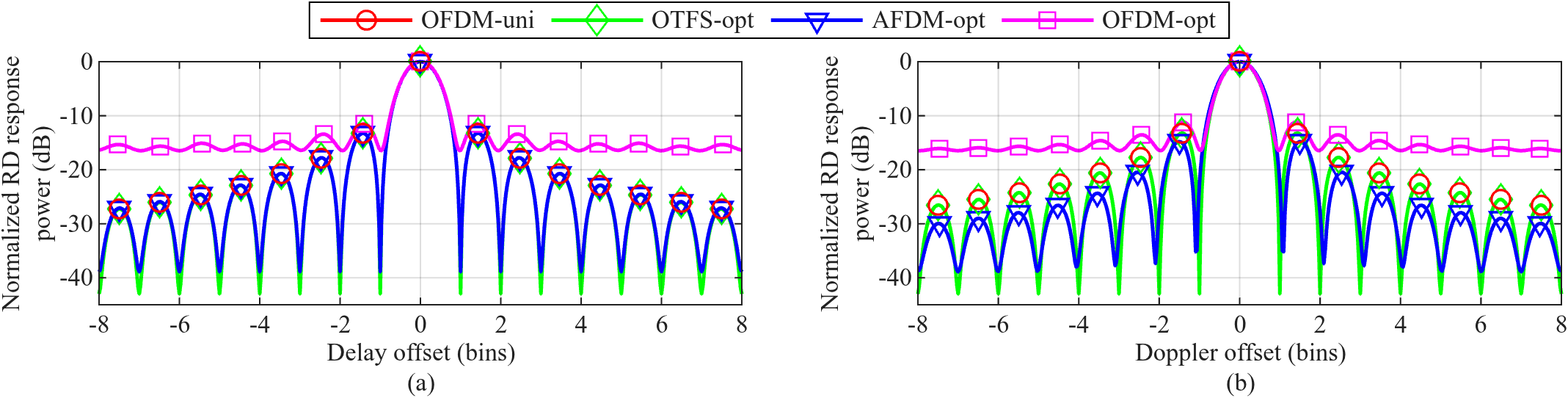}%
    \caption{Delay and Doppler cuts of the average LMMSE range--Doppler responses of a known-waveform Eve over $F=50$ accumulated frames. Each response includes the output noise power and is normalized by the mainlobe power. The sensing SNR $\rho_{\mathrm E}$ is $-10$~dB.}
    \label{fig:exp3_rd_response}
\end{figure*}

\begin{figure}[!t]
    \centering
    \includegraphics[width=\columnwidth]{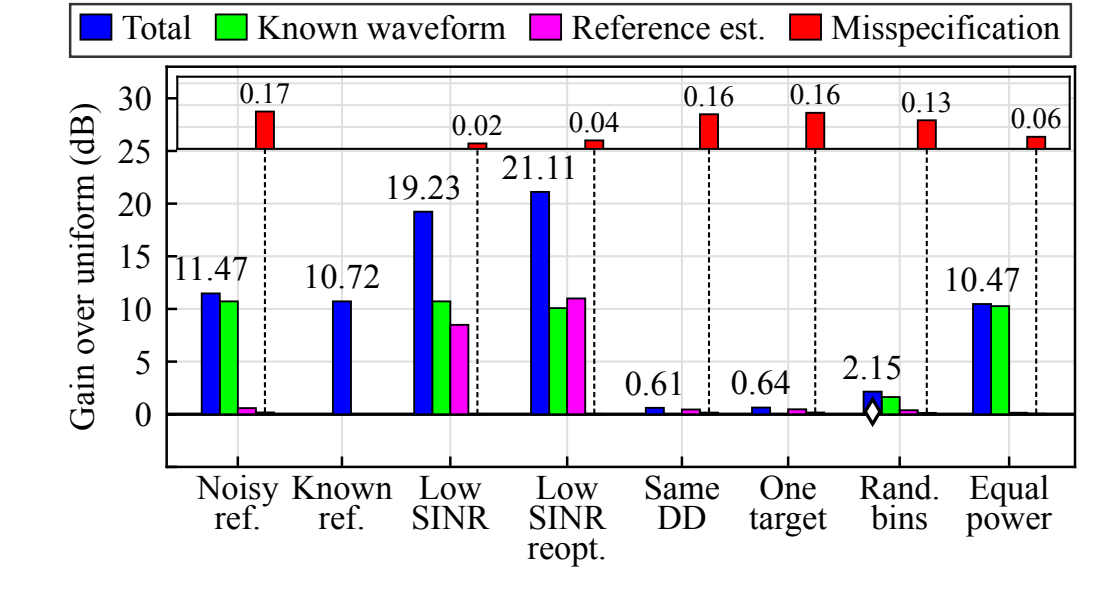}%
    \caption{Regional worst-case privacy ratio gain over uniform power at $-10$~dB sensing SNR. Noisy ref. uses Eve's mCRB. Known ref. uses the known-waveform CRB for Eve. Both low-SINR cases use $\kappa_{\mathrm e}=0$~dB at fixed Eve locations and target subsets. The geometry controls assign Eve the same DD parameters as the BS or report the largest single-target gain. The blue bar and diamond summarize the maximum and median, respectively, over $200$ feasible random sets of $16$ bins. Equal power assigns the same power to all optimized bins. The green, magenta, and red bars sum to the blue bar.}
    \label{fig:exp3_sources}
\end{figure}

\begin{figure}[t]
    \centering
    \includegraphics[width=0.9\columnwidth]{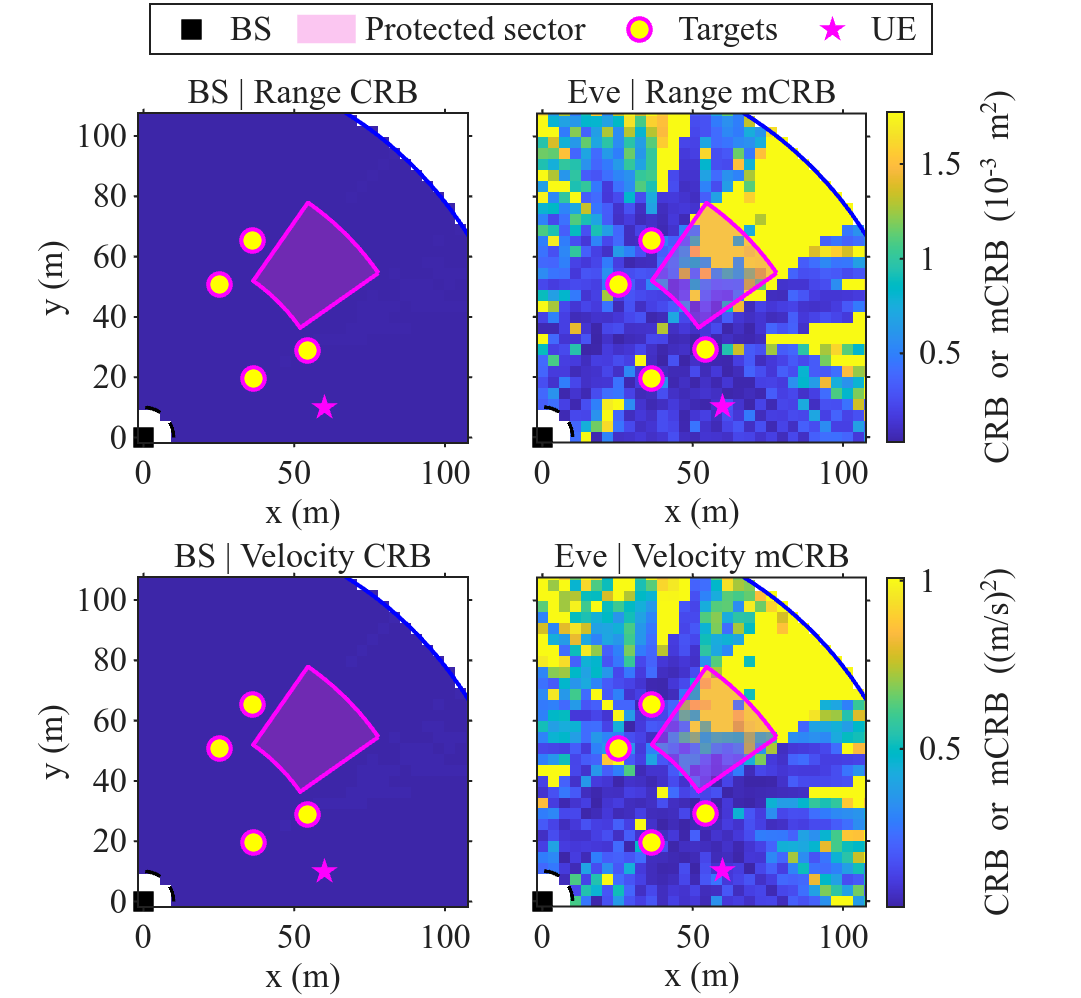}%
    \caption{Regional BS CRB and Eve's mCRB for the OFDM-opt allocation of Section~\ref{sec:ref_eve_eval}, without reoptimization.}
    \label{fig:exp3_spatial}
\end{figure}

\begin{figure}[!t]
    \centering
    \includegraphics[width=\columnwidth]{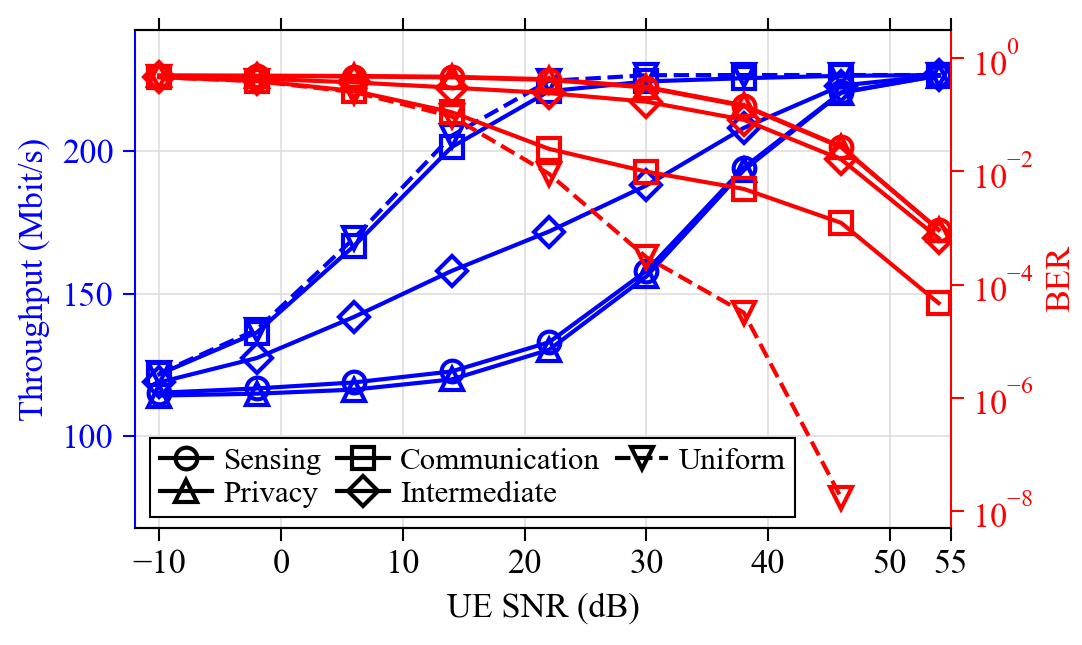}%
    \caption{Bit error rate (BER) and throughput for uncoded 64-QAM, with $1000$ frames per SNR point for each OFDM-opt design. The UE SNR is $P_{\mathrm{tx}}\|\mathbf H_{\mathrm{c},\mathrm{TF}}\|_F^2/(L^2\sigma^2_{\mathbf n_{\mathrm{c},\mathrm{TF}}})$. Throughput is the number of correctly received bits per second, given by $M\Delta f\,(T/T_{\mathrm s})N_{\mathrm{bit}}(1-\mathrm{BER})$ with $N_{\mathrm{bit}}=6$.}
    \label{fig:exp4_rate_snr}
\end{figure}

\begin{figure}[!t]
    \centering
    \includegraphics[width=\columnwidth,trim=0 0 0 6.3,clip]{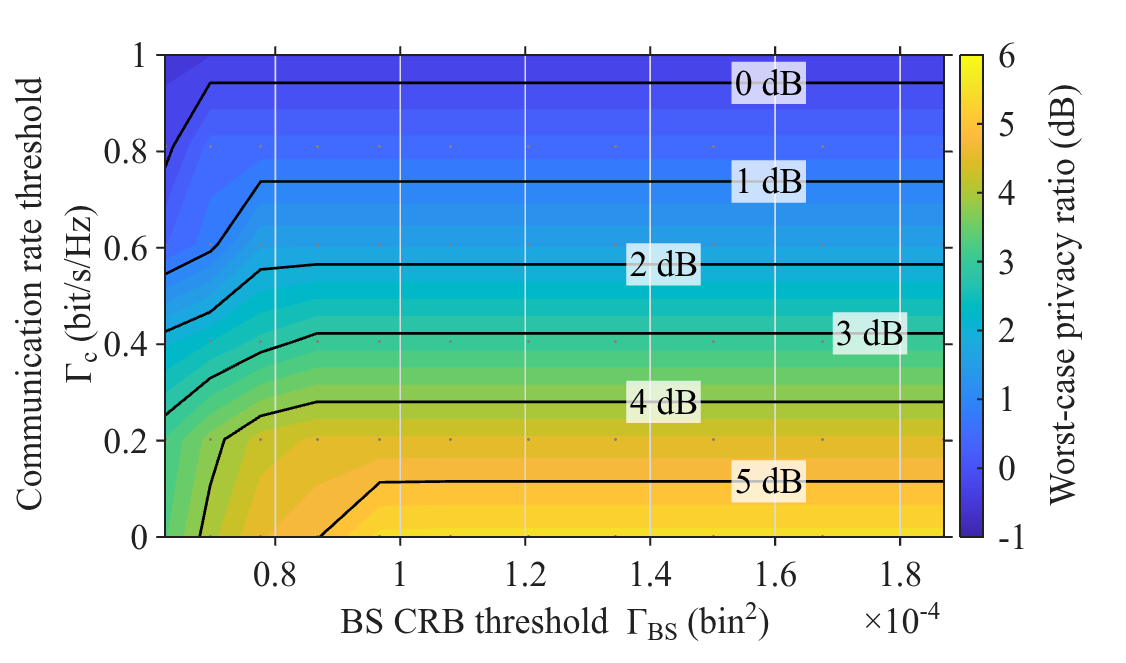}%
    \caption{Worst-case privacy ratio of OFDM-opt versus the BS CRB and communication rate thresholds. Contours are obtained by linear interpolation between the computed grid points.}
    \label{fig:exp4_constraint_surface}
\end{figure}

\subsection{Evaluation at the Reference Eve}
\label{sec:ref_eve_eval}

For comparison across waveforms, we take OFDM-uni, which assigns equal power to all TF bins,
as the baseline, while OFDM-opt, AFDM-opt, and OTFS-opt use the data-domain power allocations obtained by solving \eqref{equ:defense_wc_problem_cont}
for each waveform with $M=128$, and AFDM uses $c_1=3/(2M)$ and $c_2=\sqrt{2}/(10M^2)$~\cite{bemani_afdm_2023}.
For each allocation, $\mathbf X_{\mathrm{TF}}$ over $F=50$ frames is fixed across Monte Carlo trials,
and only the noise varies.

The BS's and Eve's receivers both use linear minimum MSE (LMMSE) acquisition and continuous DD refinement,
given the target count and their own noise variances. The BS knows its transmitted samples,
whereas Eve must reconstruct them through its reference channel. To model a more informed Eve,
we assume that Eve also knows the long-term covariance of the transmitted signal,
which is used only for LMMSE estimation of each TF bin with the corresponding diagonal entries of $\mathbf{R}_x$ and $\mathbf{\Lambda}$.

The TF power patterns in Fig.~\ref{fig:exp3_power} reflect the shaping freedom of each modulation matrix.
OTFS fixes uniform average TF power, AFDM redistributes power among symbols but not among subcarriers within a symbol,
whereas OFDM permits independent TF bin powers. The resulting TF power allocation weights the TF bins in the curvature matrices
of both the BS and Eve, as well as in Eve's score covariance matrix. Their diagonal entries set each target's effective TF aperture,
whereas their off-diagonal entries capture the inter-target DD coupling through phases set by the relative delays and Doppler
shifts between targets, thereby affecting target separability. Since the BS and Eve observe different DD parameters,
these phases differ at the two receivers, and the same weighting can preserve this separability at the BS while degrading it
at Eve.

In Fig.~\ref{fig:exp3_snr}, we compare the range and velocity MSEs with the corresponding bounds.
OFDM-opt raises Eve's mCRBs by about $20$~dB at high SNR over uniform allocation,
while increasing the BS CRBs by at most $1.6$~dB. Consistent with Fig.~\ref{fig:exp12_combined},
the OTFS-opt curves nearly overlap those of OFDM-uni, whereas AFDM-opt preserves the BS range bound but raises the BS and Eve
velocity bounds by about $4.8$ and $3.5$~dB, respectively. With the applied estimators,
the BS MSEs approach their CRBs after acquisition, which OFDM-opt shifts to a higher SNR.
Eve's MSEs saturate at high SNR and, under OFDM-opt, remain well above the local mCRBs.
This saturation arises because Eve's estimator replaces the unknown transmitted samples with the samples reconstructed through
Eve's reference channel. The reconstruction error depends only on Eve's reference channel and thus does not decrease with the
sensing SNR. As shown in Fig.~\ref{fig:exp3_rd_response}, the known-waveform responses of OFDM-uni and OTFS-opt coincide,
whereas AFDM-opt slightly broadens the Doppler mainlobe. Under OFDM-opt, most TF bins carry little power,
and the resulting noise enhancement raises Eve's acquisition threshold.

In Fig.~\ref{fig:exp3_sources}, most of OFDM-opt's $11.47$~dB gain over uniform power persists when Eve knows the waveform,
but its known-waveform part vanishes when Eve observes the same DD parameters as the BS or when only one target is present.
This identifies the DD coupling asymmetry in Remark~\ref{rem:dd_asymmetry} as the main source of the privacy gain.
Equal power on the optimized bins retains most of the gain and outperforms the best tested set of random bins,
showing the importance of TF bin selection. Moreover, with a weaker reference at fixed Eve locations and target subsets,
the gain exceeds $19$~dB and increases further after reoptimization. In this case,
Eve has less information to distinguish changes in the unknown waveform from changes in the target response,
whereas the BS knows its waveform. This reference-estimation loss therefore accounts for most of the additional gain.
In contrast, covariance misspecification shifts the worst-case privacy ratios of the optimized and uniform allocations similarly,
so its effects largely cancel in the gain.

\subsection{Regional Performance and Tradeoff Evaluation}

Fig.~\ref{fig:exp3_spatial} extends the fixed OFDM-opt allocation to the full scenario. Since each target's BS CRB is independent of Eve's location, the BS maps remain low and nearly uniform. Inside the protected sector, Eve's mCRBs are markedly larger than the BS CRBs, indicating degraded sensing at Eve. Relative to uniform power, the portion of Eve locations with an average privacy ratio below $0$~dB falls from $24.9\%$ to $2.1\%$, reflecting an overall enhancement of sensing privacy. Moreover, most Eve locations outside the protected sector also benefit, indicating that protection extends beyond the optimization region without reoptimization.

To further examine how the constraints affect the design performance, we compare four designs.
With OFDM and $M=64$, the constraints $(\Gamma_{\mathrm{BS}},\Gamma_{\mathrm c})$ in units of ($10^{-4}\,\mathrm{bin}^2$,
bit/s/Hz) are $(0.6234,0)$ for the sensing-centric design and $(1.247,0)$ for the privacy-centric design.
The intermediate design adds a rate constraint to the privacy-centric design,
$(1.247,1.012)$, whereas the communication-centric design imposes only a rate constraint,
$(\infty,1.923)$.

Fig.~\ref{fig:exp4_rate_snr} evaluates the uncoded 64-QAM performance of the allocations designed using a Gaussian-input rate
constraint. The communication-centric design maintains a throughput close to that of uniform power despite a BER penalty,
supporting the use of the rate constraint to control communication loss. The sensing-centric and privacy-centric designs increase
this cost. The tradeoff experiment in Fig.~\ref{fig:exp4_constraint_surface} shows that privacy is gained at the expense of communication
and sensing. Lowering $\Gamma_{\mathrm c}$ raises the worst-case privacy ratio,
and relaxing $\Gamma_{\mathrm{BS}}$ adds further gain mainly at low $\Gamma_{\mathrm c}$.

\section{Conclusion}
\label{sec:conclusion}

In this paper, we developed a sensing privacy framework for ISAC. We derived the BS CRB and Eve's mCRB for coupled multi-target
DD estimation, showing that the BS CRB depends on second-order TF moments,
whereas Eve's mCRB also involves fourth-order TF moments through covariance misspecification.
By analytically characterizing Eve's physical sensing ROI and the BS's ROI for priority protection,
we defined a protected sector for data-domain power allocation optimization under communication and legitimate sensing constraints.
OFDM optimization raises the worst-case privacy ratio from $-4.9$~dB under uniform power to $6.6$~dB,
with a higher BS acquisition threshold and a communication rate tradeoff. AFDM and OTFS yield only marginal gains owing to their
limited flexibility in shaping the TF power distribution. DD coupling asymmetry explains most of the OFDM gain.

\appendices
\section{Proof of Proposition \ref{proposition:min_KLD}}
\label{app:proposition1}

Since $p_{\mathrm{t},F}$ does not depend on $\boldsymbol{\vartheta}_{\mathrm{E},F}$,
minimizing the KLD in \eqref{equ:app_theta_star_KL} is equivalent to maximizing the expected working log likelihood.
Let $\Delta\boldsymbol{\mu}_{\mathrm{E},F}\triangleq\boldsymbol{\mu}_{\mathrm{E},F}(\boldsymbol{\vartheta}_{\mathrm{E},F})-\boldsymbol{\mu}_{\mathrm{E},F}(\boldsymbol{\vartheta}_{\mathrm{E},F,0})$
denote the difference between the candidate and true joint means. The residual $\mathbf{y}_{\mathrm{E},F}-\boldsymbol{\mu}_{\mathrm{E},F}(\boldsymbol{\vartheta}_{\mathrm{E},F})$
in \eqref{equ:eve_working_loglikelihood} equals $\mathbf{e}_{F,0}-\Delta\boldsymbol{\mu}_{\mathrm{E},F}$,
where $\mathbf{e}_{F,0}\triangleq\mathbf{y}_{\mathrm{E},F}-\boldsymbol{\mu}_{\mathrm{E},F}(\boldsymbol{\vartheta}_{\mathrm{E},F,0})$
has zero conditional mean. Since the working covariance is fixed, taking the expectation under \eqref{equ:p_t_eve} gives,
up to terms independent of $\boldsymbol{\vartheta}_{\mathrm{E},F}$,
\begin{equation}
\mathbb{E}_{\mathrm{t}}\{\ell_{\mathrm{w},F}\mid\mathbf{X}_{\mathrm{TF},0}\}
=-\Delta\boldsymbol{\mu}_{\mathrm{E},F}^H
\widetilde{\mathbf{C}}_{\mathrm{E},F}^{-1}
\Delta\boldsymbol{\mu}_{\mathrm{E},F}+\mathrm{const}.
\label{equ:app:proposition1}
\end{equation}
Since $\widetilde{\mathbf{C}}_{\mathrm{E},F}\succ\mathbf{0}$, the KLD in \eqref{equ:app_theta_star_KL} is minimized exactly when
$\Delta\boldsymbol{\mu}_{\mathrm{E},F}=\mathbf{0}$. By the block structure of $\mathbf{A}_F$,
this requires the surveillance-mean condition $\mathbf{H}_{\mathrm{E,s}}(\boldsymbol{\theta}_{\mathrm{E}})\mathbf{X}_{\mathrm{TF}}=\mathbf{H}_{\mathrm{E,s}}(\boldsymbol{\theta}_{\mathrm{E},0})\mathbf{X}_{\mathrm{TF},0}$
and the reference-mean condition $g_{\mathrm{E,r}}^{\mathrm{L}}\mathbf{X}_{\mathrm{TF}}=g_{\mathrm{E,r}}^{\mathrm{L}}\mathbf{X}_{\mathrm{TF},0}$.

(i) If $g_{\mathrm{E,r}}^{\mathrm{L}}\neq0$, the reference-mean condition gives $\mathbf{X}_{\mathrm{TF}}^{\star}=\mathbf{X}_{\mathrm{TF},0}$.
The surveillance-mean condition becomes $\mathbf{H}_{\mathrm{E,s}}(\boldsymbol{\theta}_{\mathrm{E}}^{\star})\mathbf{X}_{\mathrm{TF},0}=\mathbf{H}_{\mathrm{E,s}}(\boldsymbol{\theta}_{\mathrm{E},0})\mathbf{X}_{\mathrm{TF},0}$,
and the uniqueness assumption gives $\boldsymbol{\theta}_{\mathrm{E}}^{\star}=\boldsymbol{\theta}_{\mathrm{E},0}$ up to \mbox{target
ordering}.

(ii) If $g_{\mathrm{E,r}}^{\mathrm{L}}=0$, the reference-mean condition holds for every $\mathbf{X}_{\mathrm{TF}}$.
For any $\boldsymbol{\theta}_{\mathrm{E}}$ with $[\mathbf{H}_{\mathrm{E,s}}(\boldsymbol{\theta}_{\mathrm{E}})]_{l,l}\neq0$ for
all $l\in\mathcal{S}$, define $\mathbf{X}_{\mathrm{TF}}'$ by $[\mathbf{X}_{\mathrm{TF}}']_{l,f}=[\mathbf{H}_{\mathrm{E,s}}(\boldsymbol{\theta}_{\mathrm{E},0})]_{l,l}[\mathbf{X}_{\mathrm{TF},0}]_{l,f}/[\mathbf{H}_{\mathrm{E,s}}(\boldsymbol{\theta}_{\mathrm{E}})]_{l,l}$
for $l\in\mathcal{S}$ and zero otherwise. Since $\mathbf{H}_{\mathrm{E,s}}$ is diagonal,
$\mathbf{H}_{\mathrm{E,s}}(\boldsymbol{\theta}_{\mathrm{E}})\mathbf{X}_{\mathrm{TF}}'=\mathbf{H}_{\mathrm{E,s}}(\boldsymbol{\theta}_{\mathrm{E},0})\mathbf{X}_{\mathrm{TF},0}$.
Hence the minimizer of \eqref{equ:app_theta_star_KL} is not unique, i.e., the pseudo-true parameter is not unique and $\boldsymbol{\theta}_{\mathrm{E}}$
is not identifiable.
\qed

\section{Proof of Theorem \ref{theorem:eve_effective_matrices}}
\label{app:eve_effective_matrices}

Let $\mathbf{e}_F\triangleq\mathbf{y}_{\mathrm{E},F}-\boldsymbol{\mu}_{\mathrm{E},F}(\boldsymbol{\vartheta}_{\mathrm{E},F}^{\star})\in\mathbb{C}^{2LF\times1}$
be the joint residual at the pseudo-true parameter. A small perturbation $\delta\boldsymbol{\vartheta}_{\mathrm{E},F}$ induces
$\Delta\boldsymbol{\mu}_{\mathrm{E},F}\simeq\mathbf{B}_{\theta,F}\delta\boldsymbol{\theta}_{\mathrm{E}}+\mathbf{A}_F\delta\mathbf{x}_F$,
where $\delta\mathbf{x}_F\triangleq\operatorname{vec}(\delta\mathbf{X}_{\mathrm{TF}})\in\mathbb{C}^{LF\times1}$ denotes the waveform
perturbation. Substituting the first-order approximation of $\Delta\boldsymbol{\mu}_{\mathrm{E},F}$ into \eqref{equ:eve_working_loglikelihood},
with $\mathbf{e}_{\theta,F}\triangleq\mathbf{e}_F-\mathbf{B}_{\theta,F}\delta\boldsymbol{\theta}_{\mathrm{E}}$,
gives
\begin{equation}
\ell_{\mathrm{w},F}(\boldsymbol{\vartheta}_{\mathrm{E},F}^{\star}+\delta\boldsymbol{\vartheta}_{\mathrm{E},F})
\simeq c_F-\left\|\widetilde{\mathbf{C}}_{\mathrm{E},F}^{-1/2}
(\mathbf{e}_{\theta,F}-\mathbf{A}_F\delta\mathbf{x}_F)\right\|_2^2,
\label{equ:eve_local_quadratic}
\end{equation}
where $c_F=-2LF\log\pi-\log\det\widetilde{\mathbf{C}}_{\mathrm{E},F}$ is constant.
For fixed $\delta\boldsymbol{\theta}_{\mathrm{E}}$, the weighted least squares problem $\min_{\delta\mathbf{x}_F}\|\widetilde{\mathbf{C}}_{\mathrm{E},F}^{-1/2}(\mathbf{e}_{\theta,F}-\mathbf{A}_F\delta\mathbf{x}_F)\|_2^2$
has the following solution
\begin{equation}
\delta\mathbf{x}_{F,\min}
=\bigl(\mathbf{A}_F^H\widetilde{\mathbf{C}}_{\mathrm{E},F}^{-1}\mathbf{A}_F\bigr)^{-1}
\mathbf{A}_F^H\widetilde{\mathbf{C}}_{\mathrm{E},F}^{-1}\mathbf{e}_{\theta,F}.
\label{equ:eve_projection_solution}
\end{equation}

Substituting the weighted least squares solution \eqref{equ:eve_projection_solution} eliminates the waveform nuisance and gives the profile log likelihood of the locally linearized model,%
\begin{subequations}%
\label{equ:eve_profile_substitution}%
\begin{align}
\ell_{\mathrm{w},F}^{\mathrm{prof}}
&=c_F-\left\|\widetilde{\mathbf{C}}_{\mathrm{E},F}^{-1/2}
(\mathbf{e}_{\theta,F}-\mathbf{A}_F\delta\mathbf{x}_{F,\min})\right\|_2^2\\
&=c_F-\left\|\boldsymbol{\Pi}_F^{\perp}
\widetilde{\mathbf{C}}_{\mathrm{E},F}^{-1/2}\mathbf{e}_{\theta,F}\right\|_2^2,
\label{equ:eve_profile_projected_residual}
\end{align}
\end{subequations}%
where $\mathbf{A}_{\mathrm{w},F}\triangleq\widetilde{\mathbf{C}}_{\mathrm{E},F}^{-1/2}\mathbf{A}_F\in\mathbb{C}^{2LF\times LF}$
is the whitened joint waveform operator and $\boldsymbol{\Pi}_F^{\perp}\triangleq\mathbf{I}_{2LF}-\mathbf{A}_{\mathrm{w},F}(\mathbf{A}_{\mathrm{w},F}^H\mathbf{A}_{\mathrm{w},F})^{-1}\mathbf{A}_{\mathrm{w},F}^H\in\mathbb{C}^{2LF\times2LF}$.
The Hermitian, idempotent $\boldsymbol{\Pi}_F^\perp$ gives $\mathbf{P}_F=\widetilde{\mathbf{C}}_{\mathrm{E},F}^{-1/2}\boldsymbol{\Pi}_F^{\perp}\widetilde{\mathbf{C}}_{\mathrm{E},F}^{-1/2}$
as in \eqref{equ:eve_projector}, with $\mathbf{P}_F\mathbf{A}_F=\mathbf{0}$.
Hence $\ell_{\mathrm{w},F}^{\mathrm{prof}}(\delta\boldsymbol{\theta}_{\mathrm{E}})=c_F-\mathbf{e}_{\theta,F}^H\mathbf{P}_F\mathbf{e}_{\theta,F}$.
Differentiating with respect to the real vector $\delta\boldsymbol{\theta}_{\mathrm{E}}$ and evaluating at zero yields $\boldsymbol{\eta}_{\theta,F}=2\Re\{\mathbf{B}_{\theta,F}^H\mathbf{P}_F\mathbf{e}_F\}$.
Its expected negative derivative is
\begin{equation}
\mathbf{J}_{\theta,F}
=-2\Re\!\left\{\mathbf{B}_{\theta,F}^H\mathbf{P}_F
\frac{\partial\mathbf{e}_{\theta,F}}{\partial\delta\boldsymbol{\theta}_{\mathrm{E}}^T}\right\}
=2\Re\{\mathbf{B}_{\theta,F}^H\mathbf{P}_F\mathbf{B}_{\theta,F}\},
\label{equ:eve_profile_hessian}
\end{equation}
which proves \eqref{equ:eve_projected_J}.

For the target score covariance matrix, Proposition~\ref{proposition:min_KLD} gives $\mathbb{E}_{\mathrm{t}}\{\mathbf{e}_F\mid\mathbf{X}_{\mathrm{TF}}\}=\mathbf{0}$.
The proper complex Gaussian residual in \eqref{equ:p_t_eve} has conditional moments $\mathbb{E}_{\mathrm{t}}\{\mathbf{e}_F\mathbf{e}_F^H\}=\mathbf{C}_{\mathrm{E},F}(\mathbf{X}_{\mathrm{TF}})$
and $\mathbb{E}_{\mathrm{t}}\{\mathbf{e}_F\mathbf{e}_F^T\}=\mathbf{0}$.
{
Expanding $\boldsymbol{\eta}_{\theta,F}=\mathbf{B}_{\theta,F}^H\mathbf{P}_F\mathbf{e}_F+(\mathbf{B}_{\theta,F}^H\mathbf{P}_F\mathbf{e}_F)^\ast$
using these moments and $\mathbf{P}_F=\mathbf{P}_F^H$ yields
\begin{equation}
\begin{aligned}
\mathbf{K}_{\theta,F}
&=\operatorname{Cov}_{\mathrm{t}}\!\left(2\Re\{\mathbf{B}_{\theta,F}^H\mathbf{P}_F\mathbf{e}_F\}
\,\middle|\,\mathbf{X}_{\mathrm{TF}}\right)\\
&=2\Re\{\mathbf{B}_{\theta,F}^H\mathbf{P}_F
\mathbf{C}_{\mathrm{E},F}(\mathbf{X}_{\mathrm{TF}})\mathbf{P}_F\mathbf{B}_{\theta,F}\},
\end{aligned}
\label{equ:eve_score_covariance_elimination}
\end{equation}
which proves \eqref{equ:eve_projected_K}.
Hence, \eqref{equ:eve_profile_hessian} and \eqref{equ:eve_score_covariance_elimination} yield the mCRB in \eqref{equ:eve_conditional_mcrb}.
When $\mathbf{C}_{\mathrm{E},F}(\mathbf{X}_{\mathrm{TF}})=\widetilde{\mathbf{C}}_{\mathrm{E},F}$,
the identity $\mathbf{P}_F\widetilde{\mathbf{C}}_{\mathrm{E},F}\mathbf{P}_F=\mathbf{P}_F$ gives $\mathbf{K}_{\theta,F}=\mathbf{J}_{\theta,F}$,
so the mCRB reduces to the CRB.
\qed
}

\end{document}